\documentclass{ieeeaccess}

\usepackage{cite}
\usepackage{amsmath,amssymb,amsfonts}
\usepackage{algorithmic}
\usepackage{graphicx}
\usepackage{textcomp}
\usepackage{bm}

\usepackage{booktabs}     
\usepackage{url}          
\usepackage{xcolor}
\usepackage{multirow}     

\makeatletter
\AtBeginDocument{\DeclareMathVersion{bold}
\SetSymbolFont{operators}{bold}{T1}{times}{b}{n}
\SetSymbolFont{NewLetters}{bold}{T1}{times}{b}{it}
\SetMathAlphabet{\mathrm}{bold}{T1}{times}{b}{n}
\SetMathAlphabet{\mathit}{bold}{T1}{times}{b}{it}
\SetMathAlphabet{\mathbf}{bold}{T1}{times}{b}{n}
\SetMathAlphabet{\mathtt}{bold}{OT1}{pcr}{b}{n}
\SetSymbolFont{symbols}{bold}{OMS}{cmsy}{b}{n}
\renewcommand\boldmath{\@nomath\boldmath\mathversion{bold}}}
\makeatother

\def\BibTeX{{\rm B\kern-.05em{\sc i\kern-.025em b}\kern-.08em
    T\kern-.1667em\lower.7ex\hbox{E}\kern-.125emX}}

\begin{document}

\history{Received 23 October 2026, accepted 5 December 2026, date of publication 10 December 2026, date of current version 18 December 2026.}
\doi{10.1109/ACCESS.2026.3762359}
\vol{14}\year{2026}\setcounter{page}{197053}

\title{Physics-Aware Action Shaping for Safe Reinforcement Learning
       of Tilt-Rotor VTOL Velocity Control}

\author{%
  \uppercase{Wan Faris Aizat Wan Aasim}\authorrefmark{1},
  \uppercase{Ahmad Mahmood}\authorrefmark{2},
  \uppercase{James Richard Forbes}\authorrefmark{3},
  \IEEEmembership{Member, IEEE},
  and
  \uppercase{Mohamed Okasha}\authorrefmark{1},
  \IEEEmembership{Member, IEEE}%
}

\address[1]{Department of Mechanical and Aerospace Engineering,
            UAE University, Al Ain, UAE}
\address[2]{Electrical Engineering Department, University of Management
            and Technology, Lahore, Pakistan}
\address[3]{Department of Mechanical Engineering, McGill University,
            Montreal, QC, Canada}

\tfootnote{%
  This work was supported by the Mechanical and Aerospace Engineering
Department, College of Engineering, United Arab Emirates University (UAEU),
through a university grant (Grant Code: G00005299). This is the author-prepared version of the article published in \emph{IEEE Access}, vol.~14, pp.~197053--197078, 2026, DOI: 10.1109/ACCESS.2026.3762359. \copyright~2026 The Authors. Licensed under a Creative Commons Attribution 4.0 License (https://creativecommons.org/licenses/by/4.0/).}%

\markboth
{Wan Aasim \emph{et al.}: Physics-Aware Action Shaping for Safe RL of Tilt-Rotor VTOL}
{Wan Aasim \emph{et al.}: Physics-Aware Action Shaping for Safe RL of Tilt-Rotor VTOL}

\corresp{Corresponding author: Mohamed Okasha.}

\begin{abstract}
A reinforcement learning (RL) outer loop in cascade autonomous aerial vehicle (AAV) control issues velocity commands that, unchecked, can exceed what the vehicle can realise. On a quad tilt-rotor vertical take-off and landing (VTOL) aircraft, whose actuator authority depends on rotor tilt and roll, feasibility is per-axis and state-dependent, which safe-RL methods commonly address by projection hidden from the agent or unenforced penalties. The proposed Physics-Aware Action Shaper is a dual-role module at that interface. Each step it derives per axis, from current tilt and roll authority, the largest speed from which the vehicle can stop, clips the agent's command to it, and returns the plan velocity with command quality and smoothness scores as observations and reward terms. Twin Delayed Deep Deterministic Policy Gradient (TD3) is used unmodified. Over a simulated five-stage curriculum (1 m at 10 degrees tilt to 5 m at 30 degrees; five seeds per condition, survival-gated), four of five seeds passed the first gate with 99.5 to 100\% random-target success and no safety termination. One chain reached the full envelope and, as a single-chain case study, matched a classical Finite Time Lyapunov Control cascade on identical episodes (100\% against 98.5\% success). In first-stage ablations no seed learned without the shaper, none passed the gate without enforcement, and without signals every policy relied on enforcement (at most 0.5\% success without it). A run-time physics ceiling enforcing kinematic stop-feasibility is a viable safety mechanism for cascade RL under state-dependent actuator authority; closed-loop safety was measured in nominal simulation.
\end{abstract}


\titlepgskip=-21pt

\maketitle

\section{Introduction}
\label{sec:intro}

\PARstart{H}{ybrid} quad tilt-rotor vertical take-off and landing (VTOL) autonomous aerial
vehicles (AAVs) combine the hover capability of multirotor designs with the extended
range and endurance of fixed-wing flight, making them an attractive platform
for logistics delivery, infrastructure inspection, and persistent
surveillance~\cite{Bauersfeld2021, Cardoso2021}.
Autonomous hover-mode waypoint navigation on such platforms places a specific
demand on the outer-loop controller. Velocity commands must drive the vehicle toward the target while remaining within the vehicle's current kinematic
stopping capacity at every step.
On a quad tilt-rotor, available deceleration authority is a state-dependent
function of rotor tilt angle, current thrust allocation, and inertial
velocity.
Because this authority varies with state and differs between axes, static
command bounds alone cannot satisfy the feasibility requirement.
Deep reinforcement learning (DRL) is an attractive candidate for autonomous 
navigation on such platforms because it requires no explicit analytical dynamics 
model for controller design, treating the vehicle's physical response as implicit 
environmental feedback rather than deriving control laws from a closed-form system model~\cite{Hwangbo2017, Azar2021}.
However, DRL training on a platform with axis-asymmetric, tilt-state-dependent
actuator authority introduces a fundamental safety problem. Policies trained
without awareness of the vehicle's instantaneous kinematic limits will routinely
exceed them, particularly in early training, producing attitude exceedances
and rate saturations that destabilise training and, on hardware, risk loss of the vehicle.

Koch et al.~\cite{Koch2018} demonstrated that DRL can replace traditional
proportional-integral-derivative (PID) controllers for inner-loop attitude
stabilisation in quadrotor AAVs, establishing reinforcement learning (RL) viability at the level of low-level flight control.
The inner/outer loop decomposition has since become the dominant structural
paradigm for AAV DRL control, in which a learned outer loop generates
reference commands consumed by a classical inner loop handling attitude
stabilisation, with the classical layer absorbing model discrepancy and
reducing the burden on the learned policy.
This cascade structure appears consistently across reviewed work on quadrotor,
multi-rotor, and VTOL AAV
control~\cite{Annaswamy2023, Han2023, Li2022, Tian2019}.
Twin Delayed Deep Deterministic Policy Gradient (TD3)~\cite{Fujimoto2018},
which addresses the Q-value overestimation bias of Deep Deterministic Policy
Gradient (DDPG)~\cite{Lillicrap2016}, has demonstrated strong convergence
stability for outer-loop navigation in complex three-dimensional
environments~\cite{Zhang2022, Wang2019}.
In all reviewed cascade designs, however, the RL outer loop forwards velocity
commands to the inner-loop controller without verifying that the vehicle can safely decelerate to rest on each axis within the available stopping distance.
On a front-tilt quadrotor, forward deceleration capacity varies continuously
with rotor tilt angle.
As the front rotors pitch to generate braking force, vertical thrust authority
decreases while lateral deceleration is independently governed by roll angle.
Each axis therefore presents a structurally distinct and time-varying
feasibility limit.

Safe RL addresses this gap through two broad families.
Methods that modify the learning algorithm include Constrained Policy
Optimisation (CPO)~\cite{Achiam2017}, Hamilton--Jacobi
reachability~\cite{Fisac2017}, and polynomial zonotope action
projection~\cite{Kochdumper2023}; these provide formal guarantees but require
either a closed-form analytical constraint model or algorithm-specific
modification to the policy update that precludes off-policy training.
Fu et al.~\cite{Fu2023} apply CPO to VTOL transition control on a ducted-fan
platform, demonstrating its value on VTOL systems, but the result targets a
different vehicle class in a different flight mode and leaves hover-mode
navigation of a geometrically coupled quad tilt-rotor unaddressed.

A second family of safe-RL methods leaves the learning algorithm unchanged,
addressing safety through external mechanisms that operate between the policy
and the environment.
Dalal et al.~\cite{Dalal2018} introduced a safety layer that learns a
one-step linearised model of constraint signals and composes an analytic
correction module on top of the policy.
For each state, the layer solves a quadratic programme in closed form,
projecting the policy action to the nearest constraint-satisfying action
before it reaches the environment.
This correction is applied silently.
The projected action replaces the policy's original command before it reaches the environment, and the agent receives no signal of the substitution in its observation or its reward; from the policy's perspective the corrected command is indistinguishable from one it selected freely.
The safety layer and the learning process do not communicate, so the agent can neither anticipate the active constraint on its next decision nor learn anything from having triggered a correction now.
Gros et al.~\cite{Gros2020} showed that naive safe projections generally
disrupt Q-learning by corrupting value estimates, and introduce a bias into
policy gradients that requires explicit correction to resolve; Suttle
et al.~\cite{Suttle2024} showed that two-stage projection approaches lose the
convergence guarantees of the underlying RL method; Markgraf
et al.~\cite{Markgraf2025} traced the root cause to action aliasing, where
multiple infeasible commands map to the same safe command, rendering the
projection Jacobian rank-deficient.
Pizarro Bejarano et al.~\cite{Bejarano2025} incorporate a safety filter into
the training loop and penalise the reward by the $L_2$ norm of the filter's
correction.
The agent receives no observation-space signal from the filter at decision
time and learns only retrospectively through a scalar correction penalty,
which measures the magnitude of the correction but carries no information
about which constraint was active, in which direction, or on which axis.
Training-time enforcement is therefore necessary but not sufficient; what is
absent is per-axis feedback that makes the feasibility constraints actionable
at decision time.
Saut\'{e} RL~\cite{Sootla2022} addresses the silence of action projection differently, without projecting or clipping any action at all.
It augments the agent's state with a safety budget signal that tracks the episode's remaining constraint allowance and reshapes the cost so that it grows sharply once the budget is exhausted; the augmentation provably recovers Markovian structure in the constraint-conditioned state space.
On the Safety Gym tasks of Sootla et al. the resulting policies drive safety cost close to zero at a task cost comparable to an unconstrained baseline. Saut\'{e} RL is therefore evidence that a reshaped-reward mechanism with no action-level enforcement can succeed, and the distinction from it cannot rest on a general claim that penalty shaping without enforcement fails.
The distinction is one of granularity.
Saut\'{e}'s budget is a single cumulative scalar that gives the agent the constraint violation remaining over the episode; it carries no information about what is kinematically feasible on any individual axis at the current instant.
On a tilt-rotor the feasible deceleration differs by axis and by state, set by the tilt limit on one axis, the roll limit on another and the attenuated thrust margin on the third, and coupled through the shared thrust (Section~\ref{sec:auth}). No single scalar budget can carry a limit that is per-axis and state-dependent.
The signal this paper's shaper returns to the agent is per-axis, instantaneous and physics-derived. Saut\'{e} RL therefore leaves this feedback deficit open; its safety performance on its own tasks stands.

The kinematic feasibility literature provides the principled foundation for
the enforcement side of this problem.
Erkorkmaz and Altintas~\cite{Erkorkmaz2001} established the jerk-limited
S-curve as the standard trajectory profile under actuator constraints,
providing the analytical framework from which stopping-distance bounds
relating vehicle speed, available deceleration, and jerk limit are derived.
Fang et al.~\cite{Fang2019} provide the complete closed-form analytical
framework including snap control and all constraint cases.
Bachler et al.~\cite{Bachler2026} extend jerk-domain allocation to tilt-rotor
configurations, reformulating the otherwise nonlinear actuator coupling as a
linear problem in the jerk domain to handle actuator rate saturations.
The kinematic foundation for per-axis enforcement is thus available in the
literature; applying it at the RL--classical control interface is the gap this
paper addresses.

Prior work on quadrotor~\cite{Hwangbo2017}, legged
platform~\cite{Jenelten2024, Peng2018}, and model-based trajectory-optimiser
control~\cite{Kang2023} uses physics-derived references as learning signals
through soft penalties against a reference velocity profile, but imposes no
hard feasibility ceiling, allowing a command to earn a high reward while
exceeding what the vehicle can physically execute.
These approaches also collapse per-axis signals into a single weighted scalar,
allowing strong performance on some axes to offset persistent failure on
others.
This masking effect is identified in the multi-criterion locomotion
literature~\cite{Huang2023} and recognised as a structural limitation of
linear scalarisation in multi-objective RL~\cite{VanMoffaert2013,
Abouelazm2024}.
On a multi-axis platform where a single-axis failure constitutes a full
manoeuvre failure, reward designs that weight axes symmetrically will
systematically under-penalise the worst-performing axis.

To the authors' knowledge, no prior work simultaneously derives per-axis
jerk-limited stopping-distance bounds for a front-tilt platform in hover mode,
uses those bounds to enforce a hard feasibility ceiling, and generates from
the same reference the per-axis learning signals that close the feedback
deficit. Enforcement and signal generation are thereby co-designed,
inseparable outputs of a single mechanism.

\subsection{Contribution}
\label{sec:contribution}

The primary contribution of this paper is the Physics-Aware Action Shaper, 
a module operating at the RL--classical control interface 
that enforces kinematic feasibility and generates physics-grounded learning 
signals from a single shared computation. The shaper is characterised by 
three interconnected properties, described below.

\noindent\textbf{Co-designed dual-role mechanism.}
A single stop-feasible velocity plan, computed each step and per axis from the vehicle's position error, velocity and attitude, clips the agent's velocity command to a ceiling whose acceleration and jerk limits follow from the platform's front-rotor tilt and roll authority.
The same plan yields the signed plan velocity, a per-axis command quality score and a command smoothness score, which the agent receives as observations and reward signals.
The two roles are structurally inseparable, as the feasibility ceiling defines the regime in which the learning signal is physically meaningful.
TD3 is used without modification, and the shaper derives its limits from real-time kinematics rather than a hand-derived constraint formulation that would need re-deriving for every new platform or operating condition.

\noindent\textbf{Empirical demonstration across a five-stage curriculum on a tilt-state-dependent platform.}
The mechanism is evaluated on hover-mode waypoint navigation of a simulated quad tilt-rotor VTOL through a five-stage curriculum that couples the actuator tilt limit to the task envelope, from $\pm 1$\,m at $10^\circ$ tilt to $\pm 5$\,m at $30^\circ$.
Five training seeds are run per condition and promotion between stages is gated on a fixed set of criteria, so the number of seeds reaching each stage is itself a reported result.
Enforcement acts on every step by construction. At the periodic evaluations the primary condition's safety terminations fell to zero at every curriculum gate, and per-axis command quality rose at the same checkpoints at which clipping released. One training chain of five reached the top of the curriculum, and its policy matched a classical Finite Time Lyapunov Control (FTLC) cascade on success rate on identical episodes with the same inner loop. This comparison is a single-chain case study and does not establish statistical equivalence between the two approaches.

\noindent\textbf{Necessity of both roles, established by survival-gated ablation and enforcement isolation.}
Three reduced conditions, each trained on five seeds at the first stage under the same gate, isolate the two roles.
Removing the shaper prevented learning on every seed. Retaining the observation and reward signals without enforcement left no seed able to pass the gate, through three distinct failure modes. Retaining enforcement without the signals produced policies that succeeded only while enforcement acted, and lost almost all success when it was removed at inference.
An enforcement-isolation campaign on frozen first-stage policies shows that the dependence on enforcement decreases with training before the gate but does not vanish at it, so the enforcement role defines the regime in which the learning signal is physically meaningful and the two roles are jointly necessary.

The remainder of this paper is organised as follows.
Section~\ref{sec:system} describes the platform and cascade architecture.
Section~\ref{sec:shaper} presents the Physics-Aware Action Shaper design.
Section~\ref{sec:training} details the task, the curriculum, the training protocol and the experimental conditions.
Section~\ref{sec:results} reports results and discussion.
Section~\ref{sec:conclusion} concludes.

\section{System Overview}
\label{sec:system}

\subsection{Platform}
\label{sec:platform}

The simulation platform is a quad tilt-rotor vertical take-off and landing
(VTOL) autonomous aerial vehicle (AAV) comprising two fixed
rear rotors (R3, R4) and two front rotors (R1, R2) that tilt about the body
$y$-axis, based on the MathWorks UAV Toolbox tilt-rotor reference
configuration~\cite{MathWorks2026,PavanN2020}.
In hover mode forward thrust is generated exclusively by tilting the front
rotors rather than pitching the airframe.
A fixed wing provides aerodynamic lift and drag, but attitude stabilisation
during hover is achieved through differential rotor thrust and front-rotor
tilt.
This introduces a direct coupling between rotor tilt angle, thrust vector
orientation, and per-axis deceleration authority that intensifies as tilt
angle increases.
The vehicle state is represented as a 13-element vector of inertial
North-East-Down (NED) positions, body-frame velocities, attitude quaternion,
and body angular rates; Euler angles are extracted from the quaternion at the 
observation interface as they are directly interpretable for result analysis, 
attitude constraint specification, and reward function tuning. The quaternion 
is retained as the internal attitude state to avoid the kinematic singularities 
that arise when using Euler angles at specific attitudes.
Body angular rates are limited to $5.0$, $4.0$ and $2.0\,\mathrm{rad/s}$ in roll, pitch and yaw; these limits bound the rate penalty of Section~\ref{sec:rewardparams} and define the body-rate termination of Section~\ref{sec:stage1}.
The platform is used as a geometric stress test. Its asymmetric actuator
layout and tilt-state-dependent dynamics cause infeasible velocity commands
to produce larger and faster dynamic violations than a symmetric platform
would, which makes it a demanding but appropriate testbed for the safety mechanism
proposed in this work.

The vehicle is modelled kinematically over the state tuple
$(\bm{p},\, \bm{v},\, \bm{q},\, \bm{\omega}) \in \mathbb{R}^3 \times \mathbb{R}^3
\times S^3 \times \mathbb{R}^3$,
where $\bm{p} \in \mathbb{R}^3$ is the inertial NED position vector,
$\bm{v} \in \mathbb{R}^3$ is the body-frame velocity,
$\bm{q} \in S^3$ is the unit attitude quaternion,
and $\bm{\omega} \in \mathbb{R}^3$ is the body angular rate vector.
The translational kinematics are:
\begin{equation}
  \dot{\bm{p}} = R(\bm{q})\, \bm{v},
  \label{eq:kinematics}
\end{equation}
where $R(\bm{q}) \in \mathrm{SO}(3)$ is the rotation matrix from body to inertial frame.
The outer-loop reinforcement learning (RL) agent issues inertial velocity commands along the vehicle's three translational axes; the subscript $i \in \{X,\, Y,\, Z\}$ indexes these axes throughout this paper.

\subsection{Cascade Structure}
\label{sec:cascade}

\begin{figure}[!t]
  \centering
  \includegraphics[width=\columnwidth]{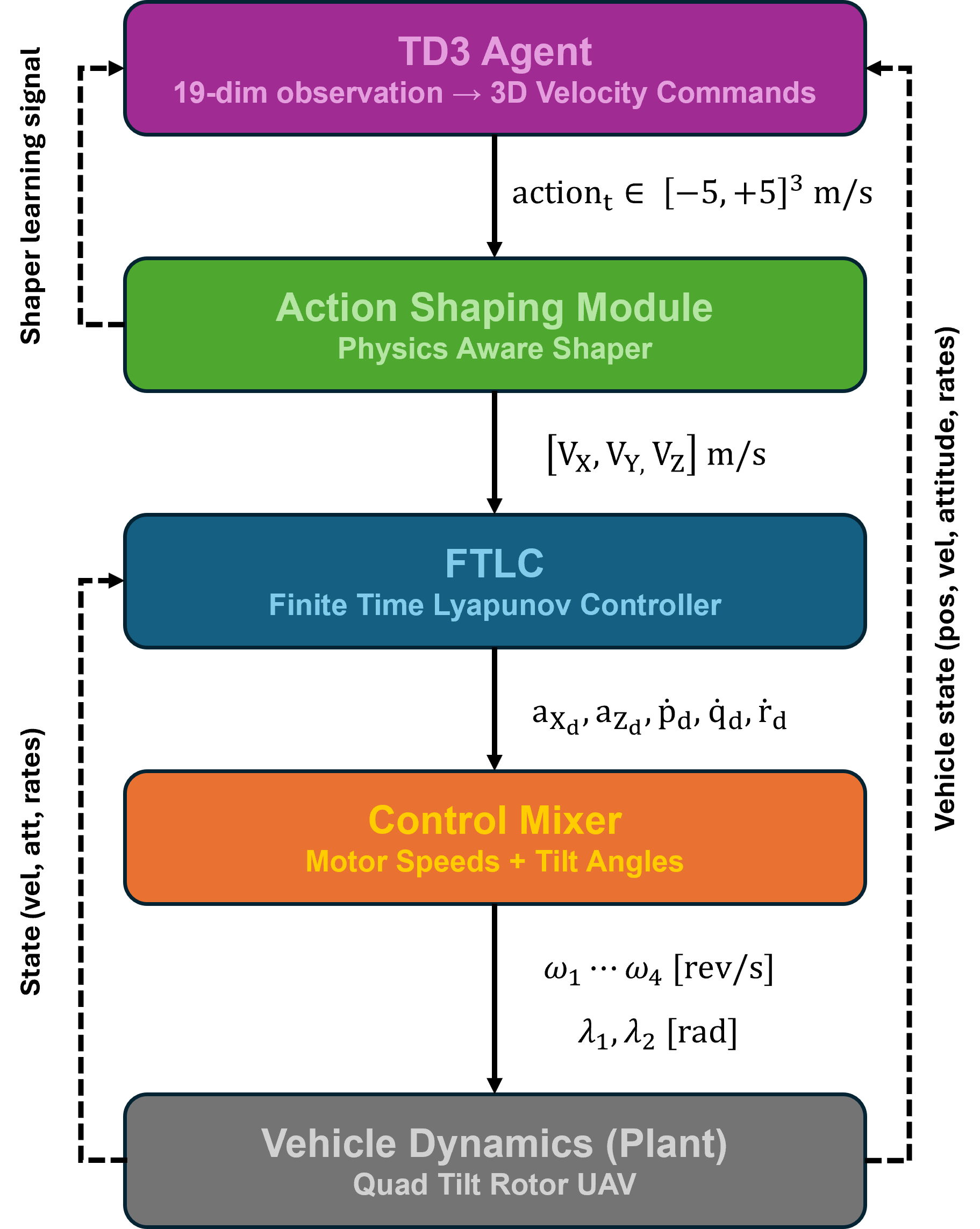}
  \caption{Cascade control architecture for the hybrid quad
           tilt-rotor VTOL. The Physics-Aware Action Shaper operates at the
           interface between the TD3 outer loop and the FTLC inner loop,
           enforcing kinematic feasibility and returning three per-step
           observation signals to the agent at every step.}
  \label{fig:cascade}
\end{figure}

Control is organised as three fixed layers in series, as illustrated in
Fig.~\ref{fig:cascade}.
A Twin Delayed Deep Deterministic Policy Gradient (TD3) agent acts as the
outer loop, issuing three-dimensional inertial velocity commands from a
normalised observation of vehicle state and task error.
These commands pass through the Physics-Aware Action Shaper before reaching
the inner loop, a Finite Time Lyapunov Control (FTLC) law based
on~\cite{Mahmood2025}, selected for its computable finite-time settling
bound~\cite{Bhat2000}.
Framed in guidance, navigation and control (GNC) terms, the RL agent
performs the guidance function, generating velocity references from position
errors, while the FTLC performs the control function, computing virtual
acceleration demands that a control mixer translates into per-rotor motor
speeds and tilt angles.

By design, the TD3 agent operates entirely in velocity space.
It has no direct access to attitude dynamics, actuator geometry, or tilt
kinematics; those are all encapsulated by the layers below it.
All layer interfaces are fixed across training stages, and no layer accesses
the internal state of any other.

\subsection{The Safety Problem at the Interface}
\label{sec:safety_problem}

On this platform the gap is safety critical beyond the general cascade case,
as rotor tilt modulates per-axis deceleration authority and a velocity
command that is dynamically realisable at one tilt state may exceed the vehicle's braking capacity at another.
The inner loop applies no feasibility test to its input, so an
infeasible command passes directly to the platform and risks overspeed
and attitude exceedance during training.

\section{Physics-Aware Action Shaper Design}
\label{sec:shaper}

\begin{figure*}[t]
  \centering
  \includegraphics[width=\textwidth]{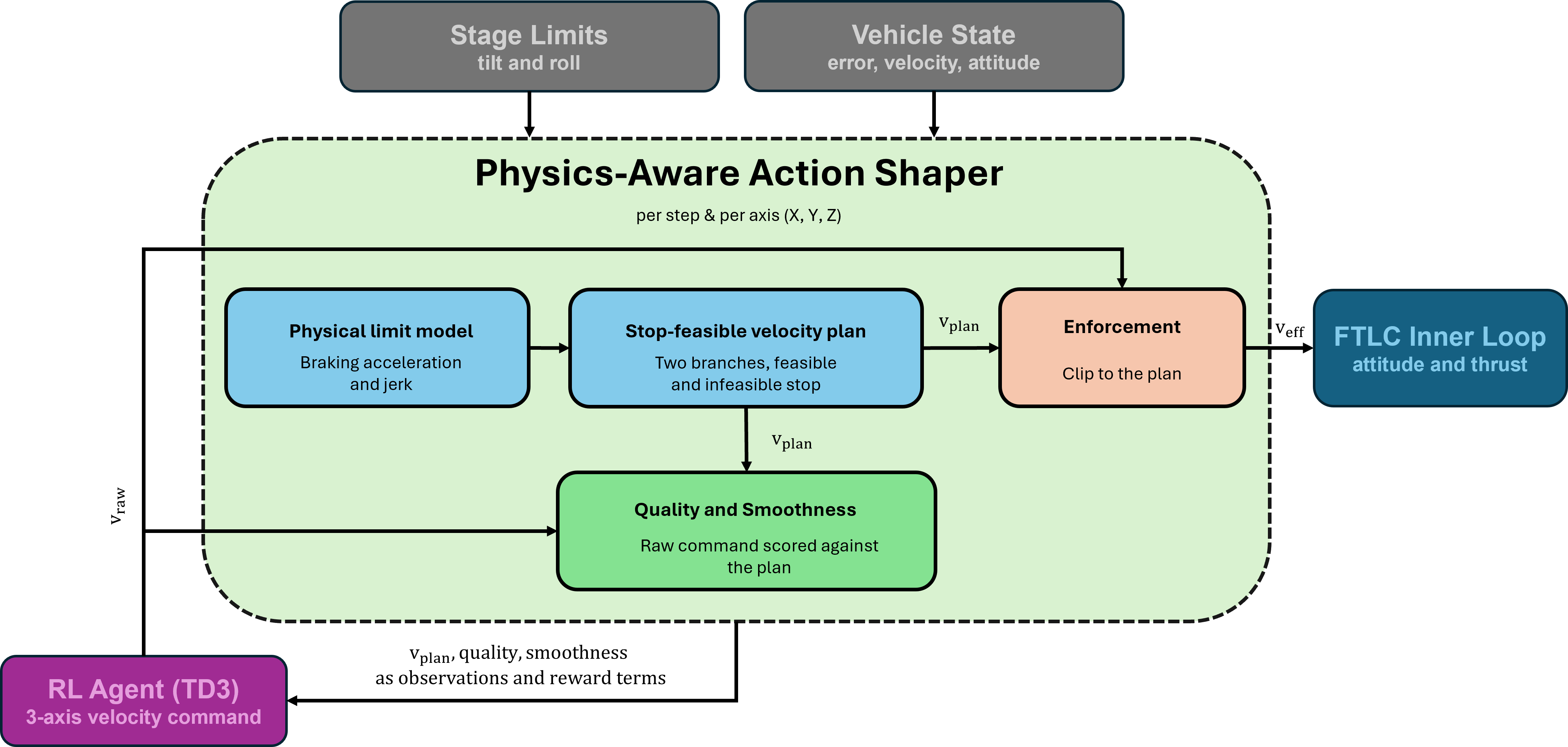}
  \caption{Architecture of the Physics-Aware Action Shaper. The shaper
  operates per step and per axis, computing a stop-feasible velocity ceiling
  from the physical limit model and the current state, clipping the raw command $v_{\mathrm{raw}}(i)$ to it to produce the enforced command $v_{\mathrm{eff}}(i)$, and scoring the raw command against the plan. The plan
  velocity, the per-axis command quality scores and the smoothness score are
  returned to the agent as observations and reward terms at every step, and
  the episode-averaged quality scales the terminal success reward.}
  \label{fig:shaper_arch}
\end{figure*}

The Physics-Aware Action Shaper sits at the cascade interface and performs two co-designed roles through a single shared computation.
At every step it computes, for each translational axis, the largest approach speed from which the vehicle can still stop within the remaining distance, given the acceleration and jerk it can generate at the current stage's tilt and roll limits and its current attitude.
The agent's velocity command is clipped to that ceiling.
The same computation yields the signed plan velocity, a per-axis score of how closely the agent's command tracked the plan, and a score of how smoothly the command evolved, which are returned to the agent as observations and reward terms (Fig.~\ref{fig:shaper_arch}).
The limits are re-derived at run time from the vehicle's actuator geometry and state, so the ceiling tightens or relaxes as tilt authority, roll authority and vertical thrust demand change.
The subsections below detail the pipeline, covering the physical limit model (Section~\ref{sec:auth}), the stop-feasible velocity plan (Section~\ref{sec:scurve}), reference enforcement (Section~\ref{sec:enforce}), command quality and smoothness scoring (Section~\ref{sec:quality}), and reward integration (Section~\ref{sec:reward}).

\subsection{Physical Limit Model}
\label{sec:auth}

For each axis $i \in \{X, Y, Z\}$ the shaper requires the braking acceleration $a_i$ the platform can physically produce, and the jerk $J_i$ with which that acceleration can be applied.
Both follow from the mechanism by which each axis generates deceleration force in hover mode, which is front-rotor tilt on the $X$ axis, body roll on the $Y$ axis and collective thrust modulation on the $Z$ axis.

Let $m$ be the vehicle mass, $g$ gravitational acceleration, $T_{h} = mg/2$ the hover thrust carried by the two tiltable front rotors, $\lambda_{\max}$ the maximum front-rotor tilt angle permitted at the current curriculum stage, and $\phi_{\mathrm{lim}}$ the roll limit at that stage.
Tilting the front rotors by $\lambda_{\max}$ while preserving their vertical hover contribution requires a rotor thrust of $T_h / \cos\lambda_{\max}$, of which the horizontal component is available for braking; the roll limit bounds the lateral component of total thrust.
The horizontal acceleration ceilings are therefore
\begin{subequations}
\label{eq:amax}
\begin{align}
  a_X &= \frac{T_h}{m}\,\frac{\sin\lambda_{\max}}{\max(\cos\lambda_{\max},\,0.1)},
  \label{eq:amaxX} \\
  a_Y &= g\,\sin\phi_{\mathrm{lim}},
  \label{eq:amaxY}
\end{align}
where the floor of $0.1$ on $\cos\lambda_{\max}$ guards the expression at large tilt and is inactive at every tilt limit used in this work ($\lambda_{\max} \le 30^\circ$).
The vertical ceiling starts from the rotor thrust margin above hover trim, $a_{Z,\mathrm{struct}} = \min\!\bigl(A_Z,\; (T_{\max} - mg)/m\bigr)$, evaluated once at episode reset, where $T_{\max}$ is the total thrust at maximum rotor speed and $A_Z = 5.0\,\mathrm{m/s^2}$ is a structural limit on vertical acceleration.
The rotor margin at trim exceeds $A_Z$, so $a_{Z,\mathrm{struct}} = A_Z$ in every reported run.
This value is then attenuated by the current tilt and roll and by the tilt and roll that the horizontal braking plan implies, since tilted front rotors and a rolled airframe both direct part of the available thrust away from the vertical:
\begin{equation}
  a_Z = a_{Z,\mathrm{struct}}\,
        \max\!\Bigl(0.05,\;
        \bigl[f_f\cos\lambda_Z + (1 - f_f)\bigr]\cos\phi_Z\Bigr),
  \label{eq:amaxZ}
\end{equation}
\end{subequations}
where $f_f = T_h/(mg) = 0.5$ is the fraction of hover thrust carried by the tiltable front rotors, $\lambda_Z = \max(\lambda_{\mathrm{curr}},\,\lambda_{\mathrm{impl}})$ is the larger of the current front-rotor tilt and the tilt implied by the horizontal braking demand, and $\phi_Z = \max(|\phi_{\mathrm{curr}}|,\,\phi_{\mathrm{impl}})$ is the corresponding roll term.
The implied angles are the attitudes the two horizontal ceilings would require if applied along the direction of the horizontal position error.
With $\psi$ the bearing of the horizontal error, $\cos\psi = e_X/\sqrt{e_X^2 + e_Y^2}$ and $\sin\psi = e_Y/\sqrt{e_X^2 + e_Y^2}$, the per-axis demands are $a_{X,\mathrm{req}} = a_X|\cos\psi|$ and $a_{Y,\mathrm{req}} = a_Y|\sin\psi|$, and inverting the thrust geometry of \eqref{eq:amaxX} and \eqref{eq:amaxY} gives
\begin{align}
  \lambda_{\mathrm{impl}} &= \operatorname{atan2}\!\left(m\,a_{X,\mathrm{req}},\; T_h\right), \nonumber\\
  \phi_{\mathrm{impl}} &= \arcsin\!\left(\min\!\left(a_{Y,\mathrm{req}}/g,\; 0.999\right)\right),
  \label{eq:implied}
\end{align}
which return exactly $\lambda_{\max}$ and $\phi_{\mathrm{lim}}$ when the full ceiling is demanded on that axis.
Using the larger of the current and implied angles ties the vertical ceiling to the attitude that the horizontal braking plan implies, so that the three per-axis plans remain mutually consistent and the vertical ceiling is never relaxed below the value the current attitude alone would give.

Vertical and horizontal authority are coupled through total thrust.
When the vehicle must arrest an ascent, the thrust reduction that braking demands leaves less thrust to be tilted for horizontal braking.
The shaper accounts for this by scaling the $X$-axis ceiling by the fraction of weight-equivalent thrust that remains after the vertical demand is met,
\begin{equation}
  a_X \leftarrow a_X
  \max\!\Bigl(0.1,\;
  1 - \frac{\operatorname{clamp}(-V_Z/\tau_{\mathrm{lag},Z},\,0,\,a_{Z,\mathrm{struct}})}{g}\Bigr),
  \label{eq:coupling}
\end{equation}
where $V_Z$ is the inertial vertical velocity (positive down) and $\tau_{\mathrm{lag},Z}$ is the vertical inner-loop lag constant introduced below, so that $-V_Z/\tau_{\mathrm{lag},Z}$ is the deceleration an ascending vehicle would need over one response time; the clamp restricts the correction to ascending motion and to what the rotors can deliver.
The correction reflects the mixer's allocation order, in which vertical thrust is set first and the front rotors tilt whatever thrust that allocation leaves them.

The jerk limit on each axis is the ceiling acceleration divided by the actuator response time constant $\tau_{\mathrm{tilt}}$,
\begin{equation}
  J_i = \frac{a_i}{\tau_{\mathrm{tilt}}},\qquad \tau_{\mathrm{tilt}} = 0.10\,\mathrm{s},
  \label{eq:jerk}
\end{equation}
which states that the full braking acceleration cannot be established faster than the tilt and thrust actuators respond.
Because $a_i$ is state dependent on the $Z$ axis and, through \eqref{eq:coupling}, on the $X$ axis, the jerk limit is re-derived at every step rather than held as a fixed constant.
Each axis also carries a first-order lag time constant $\tau_{\mathrm{lag},i} = 0.10\,\mathrm{s}$ that models the inner loop's response to a step change in commanded deceleration; it enters the infeasible-stop branch of Section~\ref{sec:scurve}.

Both constants express the same fact, that the vehicle's deceleration cannot change instantaneously, and are set to the same value, $0.10\,\mathrm{s}$, the nominal time constant of the front-rotor tilt servo in the platform model of Section~\ref{sec:platform}.
$\tau_{\mathrm{tilt}}$ bounds how fast the braking acceleration can build up, through \eqref{eq:jerk}; $\tau_{\mathrm{lag},i}$ bounds how much of a commanded deceleration step the inner loop realises within one control period, in the infeasible-stop branch.
Using the same value on all three axes assumes that the inner loop responds on the tilt servo's time scale on every axis.
A shorter value would assume a braking profile the actuators cannot follow; a longer one would lower every ceiling without a physical cause.
Neither constant was tuned against training outcomes.

The ceilings \eqref{eq:amaxX} and \eqref{eq:amaxY} depend on the stage limits $\lambda_{\max}$ and $\phi_{\mathrm{lim}}$ and are therefore constant within a curriculum stage, which preserves reward stationarity within a stage. The vertical ceiling \eqref{eq:amaxZ} and the coupling \eqref{eq:coupling} depend on the vehicle's current and implied attitude and vertical velocity and vary step by step.
Table~\ref{tab:stage_ceilings} lists the horizontal ceilings and jerk limits that \eqref{eq:amaxX}, \eqref{eq:amaxY} and \eqref{eq:jerk} give at each stage's tilt and roll limits.
The ceilings are evaluated from the body-axis thrust geometry, and the velocity plan is applied in the inertial frame.
In hover mode the platform translates through rotor tilt rather than airframe pitch, so attitude angles stay small; the residual body-to-inertial mismatch of $(1 - \cos\theta)$, at most $3.0\%$ at the $14^\circ$ roll limit, is covered by the constant safety factor of Section~\ref{sec:scurve}.

\begin{table}[!t]
  \renewcommand{\arraystretch}{1.15}
  \caption{Horizontal acceleration ceilings and jerk limits from \eqref{eq:amaxX}, \eqref{eq:amaxY} and \eqref{eq:jerk} at each stage's tilt and roll limits ($g = 9.81\,\mathrm{m/s^2}$, $\tau_{\mathrm{tilt}} = 0.10\,\mathrm{s}$). The $Z$-axis ceiling and the coupled $X$-axis reduction are state dependent and are not tabulated.}
  \label{tab:stage_ceilings}
  \centering
  \begin{tabular}{c c c c c c c}
    \toprule
    Stage & $\lambda_{\max}$ & $\phi_{\mathrm{lim}}$ & $a_X$ & $a_Y$ & $J_X$ & $J_Y$ \\
          & (deg) & (deg) & ($\mathrm{m/s^2}$) & ($\mathrm{m/s^2}$) & ($\mathrm{m/s^3}$) & ($\mathrm{m/s^3}$) \\
    \midrule
    1 & 10 & 10 & 0.86 & 1.70 &  8.6 & 17.0 \\
    2 & 17 & 11 & 1.50 & 1.87 & 15.0 & 18.7 \\
    3 & 25 & 12 & 2.29 & 2.04 & 22.9 & 20.4 \\
    4 & 27 & 13 & 2.50 & 2.21 & 25.0 & 22.1 \\
    5 & 30 & 14 & 2.83 & 2.37 & 28.3 & 23.7 \\
    \bottomrule
  \end{tabular}
\end{table}

\subsection{Stop-Feasible Velocity Plan}
\label{sec:scurve}

For each axis, the shaper first establishes the signed velocity component directed toward the target:
\begin{equation}
  v_{\mathrm{toward}}(i) = -\operatorname{sign}(e_i)\, V_i,
  \label{eq:vtoward}
\end{equation}
where $e_i$ is the signed position error and $V_i$ the inertial velocity on axis $i$; a positive value indicates that the vehicle is approaching the target on that axis and a negative value that it is receding.
The distance available for stopping accounts for these two cases:
\begin{equation}
  d_{\mathrm{eff}}(i) =
  \begin{cases}
    |e_i|
      & v_{\mathrm{toward}}(i) \geq 0, \\[6pt]
    \max\!\left(0,\; |e_i| - \dfrac{v_{\mathrm{toward}}(i)^2}{2\,a_i}\right)
      & v_{\mathrm{toward}}(i) < 0.
  \end{cases}
  \label{eq:deff}
\end{equation}
When the vehicle is receding, part of the remaining distance will be consumed reversing its motion before it can approach; \eqref{eq:deff} reserves that distance so the plan does not overestimate the stopping room.

The stop-feasible speed is the largest approach speed from which the vehicle can come to rest within $d_{\mathrm{eff}}$ under a jerk-limited deceleration profile.
With the acceleration ramping to $a_i$ at jerk $J_i$ and then holding, the distance needed to stop from an approach speed $v$ is
\begin{equation}
  d_{\mathrm{stop}}(v) = \frac{v^2}{2\,a_i} + \frac{v\,a_i}{2\,J_i},
  \label{eq:dstop}
\end{equation}
where the second term is the additional distance covered while the deceleration builds up.
Two branches cover the two kinematically distinct cases.

Branch~A, the feasible stop, applies when the vehicle can still stop within $d_{\mathrm{eff}}$.
Solving $d_{\mathrm{stop}}(v) = d_{\mathrm{eff}}$ for $v$ gives the ceiling
\begin{equation}
  v_{\mathrm{cap},A} = -\ell_i + \sqrt{\ell_i^2 + 2\,a_i\,d_{\mathrm{eff}}(i)},
  \qquad \ell_i = \frac{a_i^2}{2\,J_i},
  \label{eq:vcapA}
\end{equation}
which reduces to the constant-deceleration limit $\sqrt{2 a_i d_{\mathrm{eff}}}$ as $J_i \to \infty$ and is smaller for any finite jerk.
The ceiling falls continuously to zero as the remaining distance vanishes. There is no floor term; the vehicle's admission to the success band at non-zero speed is governed by the band's velocity tolerance in the task specification (Section~\ref{sec:stage1}).

Branch~B, the infeasible stop, applies when the vehicle is approaching ($v_{\mathrm{toward}}(i) > 0$) and its current speed already exceeds what Branch~A permits, that is, when $d_{\mathrm{stop}}(v_{\mathrm{toward}}) > d_{\mathrm{eff}}$.
The vehicle will then overshoot on this axis, and the ceiling is set to shed speed as fast as the inner loop can realise.
A step change in commanded deceleration is not tracked instantaneously; modelling the inner loop's response as a first-order lag with time constant $\tau_{\mathrm{lag},i}$, the deceleration realised over one control period $T_s$ is $a_i\,\alpha_i$ with
\begin{equation}
  \alpha_i = 1 - \exp\!\left(-T_s/\tau_{\mathrm{lag},i}\right),
  \label{eq:alpha}
\end{equation}
and the ceiling is the speed that this realisable deceleration leaves after one period:
\begin{equation}
  v_{\mathrm{cap},B} = \max\!\left(0,\;
    v_{\mathrm{toward}}(i) - a_i\,T_s\,\alpha_i\right).
  \label{eq:vcapB}
\end{equation}
With $T_s = 0.01\,\mathrm{s}$ and $\tau_{\mathrm{lag},i} = 0.10\,\mathrm{s}$, $\alpha_i \approx 0.095$.
Branch~B therefore commands the largest single-step speed reduction that the inner loop can deliver under the lag model.
Commanding the full kinematic decrement $a_i T_s$ instead would only widen the gap between commanded and achieved velocity, because the inner loop cannot track it.
Branch~A is the nominal operating path and Branch~B the recovery path.
Branch~B remains active at convergence, selected on 2.7 to 7.5\% of steps on its most active axis at every gate-pass evaluation of the primary condition across the five stages (Section~\ref{sec:res_safety}), because the platform continues to meet situations in which overshoot on an axis is momentarily unavoidable.

A constant safety factor $\kappa_{\mathrm{s}} = 0.95$ is applied to the selected ceiling to absorb modelling mismatch, including the body-to-inertial frame residual noted in Section~\ref{sec:auth}, and the result is bounded by the action bound.
The direction-signed velocity plan for axis $i$ is
\begin{equation}
  v_{\mathrm{plan}}(i) = -\operatorname{sign}(e_i)\,
    \min\!\left(\kappa_{\mathrm{s}}\,v_{\mathrm{cap}}(i),\; v_{\mathrm{abs}}(i)\right),
  \label{eq:vplan}
\end{equation}
where $v_{\mathrm{cap}}(i)$ is $v_{\mathrm{cap},A}$ or $v_{\mathrm{cap},B}$ according to the branch selected, the sign term directs the plan toward the goal on axis $i$, and $v_{\mathrm{abs}}(i) = 5.0\,\mathrm{m/s}$ is the action bound.

The factor $\kappa_{\mathrm{s}}$ is constant rather than velocity dependent because the speed-dependent effects are represented explicitly in the plan, as the finite build-up of deceleration through the jerk limit \eqref{eq:jerk} in Branch~A and the first-order tracking lag through \eqref{eq:alpha} in Branch~B.
$\kappa_{\mathrm{s}}$ covers the remaining mismatch, which does not scale with speed.
The chief term is the body-to-inertial frame residual of Section~\ref{sec:auth}, at most $1.5\%$ at the $10^\circ$ pitch limit and $3.0\%$ at the $14^\circ$ roll limit; the other is the difference between the modelled and the realised acceleration ceilings.
A $5\%$ reduction of the velocity ceiling covers the largest of these residuals with margin to spare.
Because stopping distance grows with the square of speed, the same factor reserves close to $10\%$ of the constant-deceleration stopping distance ($1 - \kappa_{\mathrm{s}}^2 = 9.75\%$) and $5\%$ of the jerk build-up distance, so the reserve is largest where the consequence of a shortfall is largest.
The trade-off the factor encodes is direct.
A smaller $\kappa_{\mathrm{s}}$ widens this reserve and makes the shaper more robust to unmodelled dynamics at the cost of a lower ceiling, more frequent clipping and slower approaches; $\kappa_{\mathrm{s}} = 1$ removes the reserve and makes stop-feasibility depend on the ceilings being realised exactly.
The value $0.95$ was fixed once from the frame-residual bound above and held constant across all five curriculum stages and every experiment reported; no sensitivity sweep over $\kappa_{\mathrm{s}}$ was conducted, and the constant is a modelling margin.

\subsection{Reference Enforcement}
\label{sec:enforce}

The raw policy command is projected onto the stop-feasible set by taking
the minimum of the plan and raw magnitudes while preserving the plan
direction:
\begin{equation}
  v_{\mathrm{eff}}(i) = \operatorname{sign}\!\left(v_{\mathrm{plan}}(i)\right)
    \min\!\left(\left|v_{\mathrm{plan}}(i)\right|,\;
                \left|v_{\mathrm{raw}}(i)\right|\right).
  \label{eq:veff}
\end{equation}
If the raw command $v_{\mathrm{raw}}(i)$ lies within the ceiling,
it is passed through unchanged.
If it exceeds $v_{\mathrm{plan}}(i)$ in magnitude, it is clipped to the nearest admissible value in the plan's direction.
Equation~\eqref{eq:veff} takes its sign from $v_{\mathrm{plan}}(i)$; the sign of $v_{\mathrm{raw}}(i)$ does not enter.
When the two disagree in sign, enforcement replaces the agent's intended direction with the plan's and suppresses the excess magnitude at the same time.
This directional override is a failure mode distinct from magnitude excess and is scored separately, through the wrong-direction quality case \eqref{eq:q_wrong}, which penalises the agent for the disagreement even as enforcement corrects it.
The shaper therefore acts as a projection operator; it maps any
policy output onto the nearest stop-feasible reference, and
$v_{\mathrm{eff}}(i)$ is the shaped velocity reference forwarded to the Finite
Time Lyapunov Control (FTLC) inner loop.
Enforcement is the only element of the shaper that can be switched off.
Disabling it passes $v_{\mathrm{raw}}(i)$ to the inner loop unchanged while the plan, the quality and smoothness scores, and the branch and ceiling telemetry continue to be computed exactly as before; the signals-only ablation condition of Section~\ref{sec:training} uses this switch.

\subsection{Command Quality and Smoothness Scoring}
\label{sec:quality}

For each axis, a quality score quantifies how closely the raw policy command
tracks the stop-feasible plan, with distinct decay modes covering
over-command, under-command, receding and zero-plan conditions.

Let $u_{\mathrm{raw}}(i) = |v_{\mathrm{raw}}(i)| / v_{\mathrm{abs}}(i)$
be the normalised raw command magnitude and
$u_{\mathrm{plan}}(i) = |v_{\mathrm{plan}}(i)| / v_{\mathrm{abs}}(i)$
be the normalised plan magnitude.
The cases are evaluated in order; the first that applies determines the score.

Axes for which $|v_{\mathrm{plan}}(i)| < \varepsilon_{\mathrm{plan}}$ are
treated as zero-plan axes. The plan is zero on such an axis, and any
non-zero raw command is penalised by a linear decay:
\begin{equation}
  q_i = \max\!\left(0,\; 1 - k_{\mathrm{zero}}\,u_{\mathrm{raw}}(i)\right),
  \quad k_{\mathrm{zero}} = 2.0.
  \label{eq:q_zero}
\end{equation}

For axes with an active plan, the score branches on directional and magnitude
alignment.
If the raw command opposes the plan direction:
\begin{equation}
  q_i = \exp\!\left(-\delta_{\mathrm{wrong}}\right),
  \quad \delta_{\mathrm{wrong}} =
        \frac{|v_{\mathrm{raw}}(i) - v_{\mathrm{plan}}(i)|}{v_{\mathrm{abs}}(i)},
  \label{eq:q_wrong}
\end{equation}
where $\delta_{\mathrm{wrong}}$ is the normalised per-axis deviation between
the raw command and the plan.
If the raw command is directionally consistent with the plan but the vehicle is receding from the target on this axis ($v_{\mathrm{toward}}(i) < -0.1\,\mathrm{m/s}$), only the excess of the command over the plan is penalised:
\begin{equation}
  q_i = \exp\!\left(-\max\!\left(0,\; u_{\mathrm{raw}}(i) - u_{\mathrm{plan}}(i)\right)\right).
  \label{eq:q_recede}
\end{equation}
The threshold of $-0.1\,\mathrm{m/s}$ on $v_{\mathrm{toward}}(i)$ separates receding motion from stationary or approaching motion for the purpose of case selection.
The remaining two cases apply when the vehicle is approaching or effectively stationary on the axis ($v_{\mathrm{toward}}(i) \ge -0.1\,\mathrm{m/s}$).
If the raw command is directionally consistent and exceeds the plan in
magnitude (over-command), let $\xi_{\mathrm{norm}} = (|v_{\mathrm{raw}}(i)|
- |v_{\mathrm{plan}}(i)|) / v_{\mathrm{abs}}(i)$ be the normalised excess.
The quality score is:
\begin{equation}
  q_i = \exp\!\left(-k_{\mathrm{over}}\,\xi_{\mathrm{norm}}\right),
  \quad k_{\mathrm{over}} = 25.0.
  \label{eq:q_over}
\end{equation}
Over-commands that exceed the ceiling represent the primary training
failure mode and receive a heavily penalised score to drive rapid policy
correction.
If the raw command is directionally consistent but below the plan in
magnitude (under-command):
\begin{equation}
  q_i = \exp\!\left(-k_{\mathrm{under}}\bigl(u_{\mathrm{plan}}(i)
        - u_{\mathrm{raw}}(i)\bigr)\right),
  \quad k_{\mathrm{under}} = 1.0.
  \label{eq:q_under}
\end{equation}
The gentle $k_{\mathrm{under}}$ reflects the asymmetry of the constraint;
an under-command is kinematically conservative and does not violate stop-feasibility, so it is penalised lightly relative to an over-command.

The magnitude of $k_{\mathrm{over}}$ is set by the asymmetry between over-command and under-command consequences.
At $\xi_{\mathrm{norm}} = 0.02$, a $2\%$ excess of the raw command over the plan relative to $v_{\mathrm{abs}}(i)$, $q_i = \exp(-25 \times 0.02) = 0.607$; at $\xi_{\mathrm{norm}} = 0.05$, $q_i = 0.287$; at $\xi_{\mathrm{norm}} = 0.10$, $q_i = 0.082$.
Under $k_{\mathrm{under}} = 1.0$ applied to an equivalent fractional shortfall, the same three deviations score $0.980$, $0.951$ and $0.905$.
A $10\%$ deviation from the plan is therefore scored as near-total quality collapse when it is an over-command that would breach the stop-feasible ceiling, but barely penalised when it is an under-command that is merely conservative.
The asymmetry is deliberate.
An under-command cannot violate stop-feasibility, while an over-command, before clipping, is exactly the condition that enforcement keeps from reaching the vehicle.
The value of $k_{\mathrm{under}}$ was arrived at by trial in early Stage~1 training.
An initial $k_{\mathrm{under}} = 10$ scored a $10\%$ shortfall at $0.37$, the same score as a $4\%$ over-command, so most of the agent's conservative commands were graded as badly as a ceiling breach; the quality signal no longer indicated in which direction to improve, and learning was visibly slower.
Reducing $k_{\mathrm{under}}$ to $1$ left a broad set of conservative commands scored as acceptable, from which the speed-utilisation reward of Channel~1 can then draw the policy toward the plan, and restored a clear gradient toward better commands.
$k_{\mathrm{over}} = 25.0$ was set high enough to make the quality signal a steep, near-binary feasibility indicator across the excess magnitudes the policy produces early in each curriculum stage, when enforcement is clipping a large fraction of commands (Section~\ref{sec:res_safety}), rather than a gently graded tracking-error metric.
A substantially larger value would collapse the score toward zero for even the smallest over-commands, weakening the gradient's ability to distinguish a marginal excess from a large one during exactly that early phase.
Because enforcement clips the over-command before it reaches the inner loop, $k_{\mathrm{over}}$ governs only how strongly the policy is steered away from the ceiling; the protection of the vehicle from crossing it rests on enforcement alone, so a different value would change the learning signal and leave the stop-feasibility guarantee unchanged.

Per-axis scores are averaged to yield the aggregate command quality score:
\begin{equation}
  \bar{q} = \frac{1}{3}\sum_{i \in \{X,Y,Z\}} q_i.
  \label{eq:qbar}
\end{equation}
The aggregate score equals 1.0 when the raw command exactly matches the plan
on all axes and degrades monotonically as the command departs from it in any
direction.
The three per-axis scores $q_i$ are returned to the agent as observations, alongside the signed plan velocities $v_{\mathrm{plan}}(i)/v_{\mathrm{abs}}(i)$ and the smoothness score of \eqref{eq:smooth}. The aggregate $\bar q$ enters the reward through Channel~2, and the episode averages of the $q_i$ enter the terminal multiplier of Channel~4 (Section~\ref{sec:reward}).
All scores are computed from the raw command $v_{\mathrm{raw}}(i)$, the action the agent actually issued and the one stored in its replay buffer; the enforced command $v_{\mathrm{eff}}(i)$ does not enter them, so the learning signal attributes quality to what the policy did.

Command smoothness is scored independently by measuring the change in the
raw velocity command between consecutive steps.
Let $\Delta v_{\mathrm{norm}}(i)$ be the normalised inter-step command
change on axis $i$:
\begin{equation}
  \Delta v_{\mathrm{norm}}(i) =
    \frac{v_{\mathrm{raw},\mathrm{now}}(i) - v_{\mathrm{raw},\mathrm{prev}}(i)}
         {v_{\mathrm{abs}}(i)},
  \label{eq:dvnorm}
\end{equation}
where $v_{\mathrm{abs}}(i)$ is equal on all axes.
The mean normalised slew rate and smoothness score are then:
\begin{equation}
  \rho = \frac{1}{3}\sum_{i \in \{X,Y,Z\}} \left|\Delta v_{\mathrm{norm}}(i)\right|,
  \label{eq:rho}
\end{equation}
\begin{equation}
  s = \exp(-k_s\,\rho), \quad k_s = 1.0.
  \label{eq:smooth}
\end{equation}
A smoothness score $s = 1.0$ indicates no inter-step command change; $s$
decays toward zero as the normalised slew rate $\rho$ increases, and the first step of every episode scores $1.0$ because the previous raw command is reset to zero.
The score enters the agent's observation from Stage~1 onward and the reward function as a penalty from Stage~2 (Section~\ref{sec:reward}), so that the agent has already learned to read the signal for one full stage before it carries a reward consequence.
Per-axis components $\Delta v_{\mathrm{norm}}(i)$ are retained as diagnostic
telemetry.

\subsection{Reward Integration}
\label{sec:reward}

The stop-feasible velocity plan computed in Section~\ref{sec:scurve} integrates into
the training objective through four purpose-designed reward channels.
These channels are the mechanism through which the learning signal flows
from the plan into the policy gradient.
All weights are per-stage values; the full weight table
by stage is given in Training Setup (Section~\ref{sec:rewardparams}) for
reproducibility.

\noindent\textbf{Channel~1: Tent-function speed utilisation reward.}
The plan $v_{\mathrm{plan}}(i)$ serves two roles, as a feasibility
ceiling and as a positive velocity target.
A quadratic tent function rewards the agent for matching the plan speed.
Let the per-axis utilisation term and the per-step speed utilisation reward be:
\begin{equation}
  \Delta u_i = \max\!\left(0,\; 1 -
    \frac{\bigl|\,v_{\mathrm{toward}}(i) - |v_{\mathrm{plan}}(i)|\,\bigr|}
         {\max\!\left(|v_{\mathrm{plan}}(i)|,\, W_{\mathrm{tol}}\right)}
    \right),
  \label{eq:dutil}
\end{equation}
\begin{equation}
  r_{\mathrm{speed}} = w_{\mathrm{speed}}\, T_s \sum_{i \in \{X,Y,Z\}} \Delta u_i^2 ,
  \label{eq:rspeed}
\end{equation}
where $W_{\mathrm{tol}}$ is the success-band velocity tolerance of Section~\ref{sec:stage1}, which keeps the denominator from vanishing as the plan velocity approaches zero near the target.
The tent peaks at 1.0 when the vehicle's toward-target speed matches the plan
and falls symmetrically on either side; the quadratic exponent sharpens the
peak to discourage the agent from treating the plan as an approximate target.
This channel makes the plan an active positive reference; a command that
stays well below the ceiling is penalised alongside one above it.
The tent half-width of $W_{\mathrm{tol}}$ prevents
the reward from degenerating to a point function at zero remaining error,
consistent with the success-band velocity tolerance of Section~\ref{sec:stage1}.

\noindent\textbf{Channel~2: Per-step per-axis quality penalty.}
The aggregate command quality penalty is applied at every step, inside the success band as well as outside it:
\begin{equation}
  r_{\mathrm{quality}} = -w_{\mathrm{quality}} \left(\frac{1}{3}\sum_{i \in \{X,Y,Z\}}
        \left(1 - q_i\right)\right)T_s .
  \label{eq:rqual}
\end{equation}
It prevents the agent from developing a policy that reaches the goal
reliably while issuing physics-inconsistent commands once inside the success
band.
The per-axis mean formulation means that poor quality on any single axis
contributes directly to the penalty regardless of the other two.

\noindent\textbf{Channel~3: Command smoothness penalty.}
A smoothness penalty is applied outside the success band:
\begin{equation}
  r_{\mathrm{smoothness}} = -w_{\mathrm{smoothness}}\left(1 - s\right)T_s .
  \label{eq:rsmooth}
\end{equation}
The penalty is active outside the success band only, where command jitter translates directly into tilt and thrust transients. Its weight is zero in Stage~1 and is set to $2$ from Stage~2 onward, so the smoothness score is present in the observation for a full stage before it carries a reward consequence.
The weight is deliberately small relative to the quality penalty; the smoothness term is a regulariser on how the command evolves, and feasibility is carried by the quality signal alone.

\noindent\textbf{Channel~4: Quality-scaled terminal success reward.}
The per-step quality penalty grades each command in isolation; it cannot express that a success reached through consistently well-commanded navigation is worth more than one reached through a sequence of clipped commands that enforcement rendered safe.
Channel~4 supplies that episode-level grading by scaling the terminal success reward with two independent multipliers, a settling multiplier $\kappa_{\mathrm{settle}}$ that measures how well centred and slow the vehicle is at the moment the dwell requirement is met, and a navigation quality multiplier $\kappa_{\mathrm{nav}}$ built from the episode-averaged per-axis command quality.
\begin{align}
  m_{p,i} &= \exp\!\left(-\lambda_p\,|e_i|\right), \nonumber\\
  m_{v,i} &= \exp\!\left(-\lambda_{\mathrm{vs}}\,|V_i|\right), \quad i \in \{X,Y,Z\},
  \label{eq:multterms}
\end{align}
\begin{equation}
  \kappa_{\mathrm{settle}} = f_{\mathrm{settle}}
    + (1 - f_{\mathrm{settle}})
    \prod_{i} m_{p,i}\prod_{i} m_{v,i}.
  \label{eq:ksettle}
\end{equation}
The settling multiplier \eqref{eq:ksettle} lies in
$[f_{\mathrm{settle}},\, 1.0]$ and applies exponential decay to per-axis position error
and velocity at dwell completion, with all six per-axis scalars aggregated
by product; both centring and low approach speed must hold across all axes
for $\kappa_{\mathrm{settle}}$ to approach 1.0.
The floor $f_{\mathrm{settle}} = 0.5$ ensures even edge-dwelling at speed
carries partial credit, and the decay constants $\lambda_p$ and $\lambda_{\mathrm{vs}}$ are the same two that form the per-step hover-centring term of Section~\ref{sec:rewardparams}, so the per-step centring gradient and the terminal settling credit measure the same quantity.
The navigation quality multiplier aggregates command quality over the navigation phase.
Let $\bar q_i$ be the mean of $q_i$ over the steps of the episode spent outside the success band; the worst-axis-dominant blend
\begin{equation}
  b_{\mathrm{nav}} = 0.65\,\min_i \bar q_i + 0.35\,\frac{1}{3}\sum_i \bar q_i
  \label{eq:bnav}
\end{equation}
weights the weakest axis at nearly two thirds, because a multi-axis vehicle that is poorly commanded on one axis is poorly commanded as a whole, and
\begin{equation}
  \kappa_{\mathrm{nav}} = f_{\mathrm{nav}} + (1 - f_{\mathrm{nav}})\, b_{\mathrm{nav}},
  \qquad f_{\mathrm{nav}} = 0.25 .
  \label{eq:knavmult}
\end{equation}
The multiplier lies in $[f_{\mathrm{nav}},\, 1.0]$; its floor guards against
cold-start value collapse during early exploration.
The quality-scaled success reward is
\begin{equation}
  r_{\mathrm{success}} = R_{\mathrm{success}}\,
    \kappa_{\mathrm{settle}}\, \kappa_{\mathrm{nav}} .
  \label{eq:rsuccess}
\end{equation}
The base $R_{\mathrm{success}} = m_s\, w_{\mathrm{dist}}\, T_{\mathrm{episode}} / E_X$ scales with the distance weight and episode length so that the terminal reward stays commensurate with the accumulated per-step potential; the stage multiplier $m_s$ is listed with the other per-stage weights in Section~\ref{sec:training}.
Together, the two multipliers ensure a well-commanded, well-settled success
earns considerably more than a carelessly executed one.

Channel~2 grades every command as it is issued, inside the success band as well as outside it; Channel~4's two multipliers grade the episode as a whole at its end, and because they are independent, poor command quality and poor settling are penalised separately without one masking the other.
The four channels combine as follows.
Channel~1 rewards speed matching to the plan at every step, independent of success-band membership, and Channel~2 applies its per-axis quality penalty at every step.
Channel~3 applies its smoothness penalty outside the success band only, and only from Stage~2 onward; in Stage~1 the smoothness score is present in the observation (Section~\ref{sec:quality}) but its weight is zero.
Channel~4 applies once, at the step on which a successful dwell completes.
Let $\mathbb{I}_{\mathrm{band}}(t)$ indicate that all three axes satisfy the success-band position and velocity criteria of Section~\ref{sec:stage1} at step $t$, $\mathbb{I}_{\mathrm{stage} \geq 2}$ that the current curriculum stage is 2 or later, and $\mathbb{I}_{\mathrm{dwell}}(t)$ that step $t$ completes a successful dwell.
The combined shaper reward at step $t$ is
\begin{multline}
  r_{\mathrm{shaper}}(t) = r_{\mathrm{speed}}(t) + r_{\mathrm{quality}}(t) \\
    + \bigl(1 - \mathbb{I}_{\mathrm{band}}(t)\bigr)\,\mathbb{I}_{\mathrm{stage} \geq 2}\, r_{\mathrm{smoothness}}(t) \\
    + \mathbb{I}_{\mathrm{dwell}}(t)\, r_{\mathrm{success}} .
  \label{eq:reward_shaper_combined}
\end{multline}
The three per-step terms of \eqref{eq:reward_shaper_combined} are the shaper-derived part of the total step reward \eqref{eq:reward_total} in Section~\ref{sec:training}, where the remaining terms, the terminal block and the global scale are given; $r_{\mathrm{success}}$ is added once at episode termination rather than accumulated per step.

\begin{table*}[!t]
  \renewcommand{\arraystretch}{1.2}
  \caption{Physics-Aware Action Shaper parameters. All values are fixed across the five curriculum stages; the acceleration and jerk limits they act on are derived at run time from the physical limit model, \eqref{eq:amax} to \eqref{eq:jerk}.}
  \label{tab:shaper_params}
  \centering
  \begin{tabular}{l p{5.6cm} c c c}
    \toprule
    \textbf{Symbol} & \textbf{Parameter} & \textbf{Value} & \textbf{Units} & \textbf{Eq.} \\
    \midrule
    $\tau_{\mathrm{tilt}}$          & Actuator response time constant (jerk limit $J_i = a_i/\tau_{\mathrm{tilt}}$) & 0.10 & s & \eqref{eq:jerk} \\
    $\tau_{\mathrm{lag},i}$         & Inner-loop first-order lag, per axis ($X$, $Y$, $Z$) & 0.10 & s & \eqref{eq:alpha} \\
    $\kappa_{\mathrm{s}}$           & Constant safety factor on the velocity ceiling & 0.95 & --- & \eqref{eq:vplan} \\
    $f_f$                           & Fraction of hover thrust on the tiltable front rotors & 0.5 & --- & \eqref{eq:amaxZ} \\
    $v_{\mathrm{abs}}(i)$           & Action bound, per axis & $\pm 5.0$ & m/s & \eqref{eq:vplan} \\
    $T_s$                           & Control period & 0.01 & s & \eqref{eq:vcapB} \\
    $k_{\mathrm{over}}$             & Over-command quality decay & 25.0 & --- & \eqref{eq:q_over} \\
    $k_{\mathrm{under}}$            & Under-command quality decay & 1.0 & --- & \eqref{eq:q_under} \\
    $k_{\mathrm{zero}}$             & Zero-plan axis quality decay & 2.0 & --- & \eqref{eq:q_zero} \\
    $\varepsilon_{\mathrm{plan}}$   & Zero-plan threshold in quality scoring & $1\times10^{-9}$ & m/s & \eqref{eq:q_zero} \\
    $v_{\mathrm{recede}}$           & Receding-case threshold on $v_{\mathrm{toward}}$ & $-0.1$ & m/s & \eqref{eq:q_recede} \\
    $k_s$                           & Smoothness decay rate & 1.0 & --- & \eqref{eq:smooth} \\
    \bottomrule
  \end{tabular}
\end{table*}

Table~\ref{tab:shaper_params} lists the shaper's parameters.
The twelve parameters in Table~\ref{tab:shaper_params} were fixed in four different ways, and the table's role differs accordingly for each group.
The first group follows from the platform and the task specification and involves no tuning.
The front-rotor thrust fraction $f_f = T_h/(mg) = 0.5$ is the hover trim of the four-rotor layout, in which the two tiltable front rotors carry half of the weight.
The control period $T_s = 0.01\,\mathrm{s}$ is the period at which the outer loop, the shaper and the simulator advance.
The action bound $v_{\mathrm{abs}}(i) = 5.0\,\mathrm{m/s}$ is the largest velocity command the policy can issue on any axis, held constant across the five stages so that the actor's output scaling never changes between stages.
These three values enter the acceleration ceilings \eqref{eq:amax}, the lag-aware branch \eqref{eq:vcapB} and the plan bound \eqref{eq:vplan} as given quantities. The acceleration and jerk limits themselves are derived at run time from the stage tilt and roll limits through \eqref{eq:amax} to \eqref{eq:jerk} and are therefore not listed as parameters.
The second group, the two time constants $\tau_{\mathrm{tilt}}$ and $\tau_{\mathrm{lag},i}$ and the safety factor $\kappa_{\mathrm{s}}$, encodes the response of the inner loop and actuators as seen from the outer loop and is discussed individually below.
The third group, $k_{\mathrm{over}}$, $k_{\mathrm{under}}$, $k_{\mathrm{zero}}$ and $k_s$, shapes the learning signal and leaves the safety limit untouched.
Each maps a normalised command deviation onto a bounded score in $[0, 1]$.
$k_{\mathrm{zero}}$ and $k_s$ were fixed once at the listed values, and $k_{\mathrm{under}}$ was reduced from an initial value of $10$ to $1$ during early Stage~1 trials for the reason given in Section~\ref{sec:quality}. In each case the aim was a score that remains informative, neither saturated at zero nor pinned at one, over the deviations the policy actually produces.
With $k_{\mathrm{zero}} = 2$ a command on an axis whose plan is zero scores zero once it reaches half the action bound ($2.5\,\mathrm{m/s}$).
With $k_{\mathrm{under}} = 1$ the most conservative possible under-command, a zero command against a plan at the full bound, still scores $e^{-1} \approx 0.37$. With $k_s = 1$ the smoothness score never falls below $e^{-2} \approx 0.14$ even for a full-range reversal on every axis in one step, so neither score can collapse to a flat zero that carries no gradient.
The over-command constant $k_{\mathrm{over}}$, the one shaping constant whose value is consequential for the safety role, is justified in Section~\ref{sec:quality}.
The fourth group consists of thresholds that select a case or a reporting convention and carry no design freedom of the kind a tuning study would address.
The zero-plan test $\varepsilon_{\mathrm{plan}} = 10^{-9}\,\mathrm{m/s}$ is a floating-point guard that separates an exactly zero plan from any physical value. The receding threshold $v_{\mathrm{recede}} = -0.1\,\mathrm{m/s}$, one fifth of the success-band velocity tolerance $W_{\mathrm{tol}}$, is a dead band that prevents the quality score from switching between the receding and the approaching cases on velocity fluctuations near zero.
All twelve values are identical across the five curriculum stages and across every experiment reported.

\section{Training Setup}
\label{sec:training}

\subsection{Task and Curriculum}
\label{sec:stage1}

The task is hover-mode waypoint navigation in three dimensions.
Each episode initialises the vehicle at a displacement from a fixed hover setpoint, drawn uniformly per axis within the stage's envelope with a minimum displacement norm so that no episode starts inside the success band, and the agent must bring all three position errors into the success band and hold them there.
A success requires all three axes to remain simultaneously within $E_{\mathrm{tol}} = 0.25$\,m of the setpoint with per-axis velocity magnitude below $W_{\mathrm{tol}} = 0.50$\,m/s for a continuous dwell of $0.8$\,s. The episode ends on success, on a failure termination (attitude or body-rate limit, hard overspeed, workspace exit, no progress or numerical divergence) or at the $15$\,s horizon. An attitude termination occurs when roll exceeds the stage's roll limit (Table~\ref{tab:curriculum}) or pitch exceeds $10^\circ$, a body-rate termination when a body rate exceeds the limits of Section~\ref{sec:platform}, and an exceedance of both on the same step counts as one attitude-and-rate termination. A hard-overspeed termination occurs when the speed exceeds $20$\,m/s, and a workspace exit when the vehicle leaves a cube of half-width $15$\,m centred on its start position. A no-progress termination occurs when, from $12$\,s onward, the error on an axis has not at any point in the preceding second been below its initial value by at least the larger of $0.03$\,m and $1\%$ of that value; axes that start inside the band are exempt. All checks are instantaneous, identical across the five stages, and the same in the fixed-set campaigns. Time to success is measured to the completion of the dwell. The command quality used by the gate is the per-axis score averaged over the out-of-band steps of each episode and then over episodes, with the minimum over the three axes compared with the threshold of Table~\ref{tab:gate}.
There is one fixed target per episode and no in-episode target switching, and half of the training episodes start from an axis-aligned displacement so that single-axis approaches are represented in the training distribution.

Training follows a five-stage curriculum that couples actuator authority to task difficulty (Table~\ref{tab:curriculum}).
From Stage~1 to Stage~5 the initial-error envelope grows from $\pm 1$\,m to $\pm 5$\,m per axis while the permitted front-rotor tilt grows from $10^\circ$ to $30^\circ$ and the roll limit from $10^\circ$ to $14^\circ$. The shaper's acceleration ceilings follow these limits through \eqref{eq:amax} (Table~\ref{tab:stage_ceilings}), so each stage presents the agent with both a larger task and a larger feasible command set.
The success criteria, the episode horizon and the action bound are the same at every stage.
At Stage~1 the horizontal braking authority is $0.86$\,m/s$^2$ on the $X$ axis against a $1$\,m envelope, which makes stop-feasibility tight from the first stage and is why the enforcement role is isolated there.

\begin{table}[!t]
  \renewcommand{\arraystretch}{1.15}
  \caption{Curriculum stages. Envelope is the per-axis range of the initial position error; minimum norm is the smallest initial displacement; the tilt and roll limits set the shaper's ceilings through \eqref{eq:amax}. Episode horizon $15$\,s, success band $E_{\mathrm{tol}} = 0.25$\,m and $W_{\mathrm{tol}} = 0.50$\,m/s with a $0.8$\,s dwell, and action bound $\pm 5$\,m/s at every stage.}
  \label{tab:curriculum}
  \centering
  \resizebox{\columnwidth}{!}{%
  \begin{tabular}{c c c c c c c}
    \toprule
    Stage & Envelope & Min.\ norm & Tilt limit & Roll limit & Episode budget & Guard episode \\
          & (m) & (m) & (deg) & (deg) & (episodes) & (episodes) \\
    \midrule
    1 & $\pm 1$ & 0.50 & 10 & 10 & 10{,}000 & 6{,}000 \\
    2 & $\pm 2$ & 0.75 & 17 & 11 & 10{,}000 & 4{,}500 \\
    3 & $\pm 3$ & 1.00 & 25 & 12 & 10{,}000 & 4{,}500 \\
    4 & $\pm 4$ & 1.00 & 27 & 13 & 10{,}000 & 4{,}500 \\
    5 & $\pm 5$ & 1.00 & 30 & 14 & 20{,}000 & 4{,}500 \\
    \bottomrule
  \end{tabular}}
\end{table}

\subsection{TD3 Agent Configuration}
\label{sec:td3}

The reinforcement learning (RL) agent uses Twin Delayed Deep Deterministic Policy Gradient
(TD3)~\cite{Fujimoto2018}.
Network architecture is given in Table~\ref{tab:network}; fixed
hyperparameters are given in Table~\ref{tab:hyperparams}.
The observation space is 19-dimensional, comprising position error, inertial
velocity, attitude (Euler angles extracted from the attitude quaternion),
body angular rates, and the three shaper-derived per-step signals (signed
plan velocity per axis, per-axis command quality score, and command
smoothness score).
Action bounds are held constant at $\pm$5.0\,m/s across all curriculum
stages, preserving a stable RL--shaper interface and permitting direct actor
weight transfer between stages (Section~\ref{sec:trainrun}). Euler angles serve as the attitude representation in the observation space for the reasons given in Section~\ref{sec:platform}.

\begin{table}[!t]
  \renewcommand{\arraystretch}{1.2}
  \caption{Actor and critic network architecture.}
  \label{tab:network}
  \centering
  \begin{tabular}{lp{5.2cm}}
    \toprule
    \textbf{Component} & \textbf{Detail} \\
    \midrule
    \multirow{3}{*}{Actor}
      & Input(19) $\to$ LayerNorm $\to$ FC(256) $\to$ ReLU \\
      & $\to$ LayerNorm $\to$ FC(256) $\to$ ReLU \\
      & $\to$ FC(3) $\to$ Tanh $\to$ Scale[$\pm$5.0\,m/s] \\
    \midrule
    \multirow{4}{*}{Critic $\times$2 (twin)}
      & \textit{Obs path:} Input(19) $\to$ LayerNorm
        $\to$ FC(256) $\to$ ReLU $\to$ FC(256) \\
      & \textit{Act path:} Input(3) $\to$ FC(256)
        $\to$ ReLU $\to$ FC(256) \\
      & \textit{Joint:} Concat $\to$ ReLU
        $\to$ FC(256) $\to$ ReLU $\to$ FC(1) \\
    \midrule
    Observation (19-dim)
      & Position error $\times$3, inertial velocity $\times$3,
        attitude $\times$3, body rates $\times$3, shaper plan
        velocity $\times$3, command quality $\times$3,
        smoothness $\times$1 \\
    \midrule
    Action (3-dim)
      & Inertial velocity command per axis,
        scaled to $\pm$5.0\,m/s \\
    \bottomrule
  \end{tabular}
\end{table}

\begin{table}[!t]
  \renewcommand{\arraystretch}{1.2}
  \caption{TD3 hyperparameters, all stages.}
  \label{tab:hyperparams}
  \centering
  \begin{tabular}{lp{4.2cm}}
    \toprule
    \textbf{Parameter} & \textbf{Value} \\
    \midrule
    Actor / critic learning rate   & $1\times10^{-4}$ (Adam, both networks) \\
    Target network smoothing $\tau$& 0.005 \\
    Discount factor $\gamma$       & 0.999 \\
    Mini-batch size                & 1{,}024 \\
    Replay buffer capacity         & 1{,}000{,}000 transitions \\
    Policy update frequency        & 2 \\
    Warmup steps                   & 15{,}000 \\
    Target policy smoothing noise  & $\sigma = 0.20$\,m/s,
                                     clipped to $\pm$0.50\,m/s \\
    Exploration noise              & $\sigma$ decays from 0.20 (Stage~1),
                                     0.30 (Stage~2) or 0.40\,m/s (Stages~3 to~5)
                                     to one tenth of that value over training \\
    Random seeds                   & 0 to 4 (Mersenne Twister), one chain per seed \\
    \bottomrule
  \end{tabular}
\end{table}

\subsection{Training Protocol}
\label{sec:trainrun}

Every condition is trained with five seeds, and every number reported across seeds states the number of seeds behind it.
A seed fixes the network initialisation and the sequence of training targets. Training runs on parallel simulation workers, whose scheduling is not bit-reproducible, so reproducibility is established statistically across seeds, following standard practice in deep RL evaluation~\cite{Henderson2018, Agarwal2021}, and the dispersion reported across seeds includes scheduling nondeterminism as well as seed variance.

Training at each stage runs until a curriculum gate is passed or a stopping rule ends the run.
Every $250$ training episodes the current policy is evaluated greedily on $250$ freshly sampled random-target episodes of the stage. Once a random-target evaluation has met the gate's success, time-to-success, clipped-step, smoothness and command-quality criteria, the policy is also evaluated on a fixed-direction set of $120$ episodes, $20$ along each signed axis direction at the stage's envelope magnitude.
The gate is a conjunction of criteria on both sets (Table~\ref{tab:gate}), namely success rate and median time to success on each set, the per-axis fraction of steps clipped to the ceiling, the mean command smoothness score, the minimum per-axis command quality score, and the rates of no-progress, workspace, attitude, body-rate and overspeed terminations.
A step counts as clipped on an axis when the raw command exceeds the plan magnitude by more than 2\% of the action bound, $0.1\,\mathrm{m/s}$, and only on axes whose plan magnitude is at least $0.05\,\mathrm{m/s}$, so that the fraction is not inflated by steps on which the plan is essentially zero.
The agent reported for a seed at a stage is the checkpoint at the first evaluation at which every criterion holds, and training stops there; continuing past a passing evaluation degraded the policy in three of the four Stage~1 runs made under the earlier rule (Section~\ref{sec:res_survival}).
A run that does not pass is ended by one of three rules.
The performance guard stops a run whose random-target success is still below $35\%$ at or after a stage-specific episode (Table~\ref{tab:curriculum}). The episode budget ends a run at $10{,}000$ episodes, or $20{,}000$ at Stage~5. At Stage~1 only, where training starts from a random policy, two further heuristics stop a run whose success has fallen by more than $0.30$ over four evaluations while below the gate (the regression rule) or has improved by less than $0.02$ over six evaluations while below $30\%$ (the plateau rule).
The Stage~1 heuristics are disabled at Stages~2 to~5 because warm-started policies show a flat start followed by a fast rise and dips near the gate, and the heuristics, calibrated for fresh training, would stop such a run before it reached the gate.

Stage~1 trains from a random initialisation.
At each later stage the agent is warm-started from the same seed's gate-pass checkpoint of the previous stage by copying the actor weights only. The critics, target networks, optimiser state and replay buffer are freshly initialised, because the reward weights and the initial-error envelope change between stages and a previous-stage critic would estimate the value of a different reward on a different state distribution.
Promotion is therefore survival-gated.
A seed advances to the next stage only if it passed the gate of the current one; a seed that did not pass has no agent to transfer and its chain ends, and the number of seeds reaching each stage is reported as a result (Section~\ref{sec:res_survival}).
The same gate, the same stopping rules and the same stage configuration apply to every condition, so that a condition that cannot pass the gate is recorded as not reaching the next stage and is never carried forward.

\begin{table}[!t]
  \renewcommand{\arraystretch}{1.15}
  \caption{Curriculum gate criteria by stage, evaluated at every periodic evaluation; all must hold at one evaluation for the gate to pass. Success and time to success (TTS) are evaluated on both the random-target and the fixed-direction set; the clipped-step fraction is bounded on each axis separately; command quality is the minimum over the three axes.}
  \label{tab:gate}
  \centering
  \resizebox{\columnwidth}{!}{%
  \begin{tabular}{l c c c c c}
    \toprule
    Criterion & S1 & S2 & S3 & S4 & S5 \\
    \midrule
    Success rate, each set, at least (\%) & 90 & 90 & 90 & 90 & 95 \\
    Median TTS, each set, at most (s) & 7 & 8 & 10 & 10 & 10 \\
    Steps clipped, each axis, at most & 0.55 & 0.55 & 0.40 & 0.35 & 0.35 \\
    Mean smoothness score, at least & 0.80 & 0.80 & 0.80 & 0.82 & 0.85 \\
    Min.\ axis command quality, at least & 0.70 & 0.70 & 0.76 & 0.76 & 0.76 \\
    No-progress terminations, at most & 0.18 & 0.18 & 0.15 & 0.13 & 0.10 \\
    Workspace exits, at most & 0.08 & 0.08 & 0.08 & 0.07 & 0.05 \\
    Attitude terminations, at most & 0.05 & 0.05 & 0.08 & 0.06 & 0.05 \\
    Rate terminations, at most & 0.05 & 0.05 & 0.05 & 0.05 & 0.05 \\
    Overspeed terminations, at most & 0.05 & 0.05 & 0.05 & 0.05 & 0.05 \\
    \bottomrule
  \end{tabular}}
\end{table}

\subsection{Experimental Conditions and Evaluation Campaigns}
\label{sec:expconds}

Table~\ref{tab:conditions} lists the four training conditions and the two systems compared.
The primary condition, the full shaper, has enforcement and all three signals active and is trained through the five stages.
Three reduced conditions isolate the two roles at Stage~1 under the same gate.
No shaper removes enforcement and removes the signals from the observation and the reward, so the observation has $12$ elements instead of $19$; signals only, no clipping removes enforcement but keeps the signals; clipping only, no signals keeps enforcement and removes the signals, so the agent receives no signal that its command was modified.
Every condition shares the stage configuration, the reward weights that do not involve the removed signals, the $0.8$\,s dwell and the stopping rules.

Two evaluation campaigns use a fixed evaluation set rather than the fresh targets of the periodic evaluations.
An evaluation set is generated once, with every episode's initial error and random seeds stored, and is passed unchanged to every policy evaluated on it, so comparisons on it are paired episode by episode; a result is accepted only if it carries the set's hash.
The enforcement-isolation campaign evaluates ten frozen Stage~1 policies, namely the four gate-pass policies of the primary condition, the earliest checkpoint of one of them at episode $250$, and the five clipping-only policies at their episode budget. Each is evaluated twice on one Stage~1 set of $200$ random-target episodes within $\pm 1$\,m and $180$ fixed-direction episodes of $1$\,m, $30$ along each signed axis direction, with enforcement active and with enforcement removed at inference while every observation signal remains in place.
The classical-baseline campaign evaluates the Stage~5 gate-pass policy of the primary condition (System~A) and the Finite Time Lyapunov Control (FTLC) cascade (System~B) on one Stage~5 set of the same composition within $\pm 5$\,m and $5$\,m, as described in Section~\ref{sec:ftlc_baseline}.
Both campaigns run the evaluation environment with ground-truth state, no wind and the nominal plant.

\begin{table}[!t]
  \renewcommand{\arraystretch}{1.15}
  \caption{Training conditions and compared systems. Enforcement is the clipping step of \eqref{eq:veff}; signals are the plan velocity, command quality and command smoothness terms in the observation and the reward (Section~\ref{sec:quality}). Every condition is trained with five seeds under the gate of Table~\ref{tab:gate}.}
  \label{tab:conditions}
  \centering
  \resizebox{\columnwidth}{!}{%
  \begin{tabular}{l l c c l}
    \toprule
    Condition & Code & Enforcement & Signals & Stages trained \\
    \midrule
    Full shaper (primary) & EXP1 & active & active & 1 to 5 \\
    No shaper & EXP2 & removed & removed & 1 \\
    Signals only, no clipping & EXP2b & removed & active & 1 \\
    Clipping only, no signals & EXP2c & active & removed & 1 \\
    \midrule
    System A & & \multicolumn{3}{l}{RL outer loop (EXP1, Stage~5), shaper, FTLC inner loop} \\
    System B & & \multicolumn{3}{l}{FTLC cascade with the same inner loop} \\
    \bottomrule
  \end{tabular}}
\end{table}

\subsection{Reward Parameters}
\label{sec:rewardparams}

The step reward sums eight components, the five standard training terms of Table~\ref{tab:rewardcomps} and the three shaper-derived per-step terms whose design rationale is given in Section~\ref{sec:reward}.
A terminal amount is added on the step at which the episode ends, and the total is multiplied by a global scale $\sigma_r = 0.01$ before it reaches the agent.
Weight parameters carry units $\mathrm{s^{-1}}$ and scale each component by the environment step size $T_s = 0.01\,\mathrm{s}$; $w_{\mathrm{dist}}$ is a dimensionless gain on a normalised position potential.
Per-stage weight values, terminal multipliers and the stage-invariant reward constants are listed in Table~\ref{tab:weights}.
Let $\mathbb{I}_{\mathrm{band}}(t)$ be as in \eqref{eq:reward_shaper_combined}, and let $\mathbb{I}_{\mathrm{succ}}(t)$, $\mathbb{I}_{\mathrm{fail}}(t)$ and $\mathbb{I}_{\mathrm{tout}}(t)$ be the mutually exclusive indicators that step $t$ ends the episode by dwell completion, by a failure termination, or by horizon expiry. The failure terminations are numerical divergence, workspace exit, attitude or body-rate limit, hard overspeed and no progress.
The reward emitted at step $t$ is
\begin{multline}
  R(t) = \sigma_r \Bigl[ r_{\mathrm{dist}} + r_{\mathrm{speed}} + r_{\mathrm{quality}} \\
    + r_{\mathrm{att}} + r_{\mathrm{rate}}
    + \mathbb{I}_{\mathrm{band}}(t)\, r_{\mathrm{hover}} \\
    + \bigl(1 - \mathbb{I}_{\mathrm{band}}(t)\bigr)\bigl(r_{\mathrm{time}} + r_{\mathrm{smoothness}}\bigr) \\
    + \mathbb{I}_{\mathrm{succ}}(t)\, r_{\mathrm{success}}
    + \mathbb{I}_{\mathrm{fail}}(t)\, R_{\mathrm{fail}}
    + \mathbb{I}_{\mathrm{tout}}(t)\, R_{\mathrm{timeout}} \Bigr],
  \label{eq:reward_total}
\end{multline}
where $r_{\mathrm{success}} = R_{\mathrm{success}}\,\kappa_{\mathrm{settle}}\,\kappa_{\mathrm{nav}}$ is the quality-scaled success reward of \eqref{eq:rsuccess}, and the terminal bases scale with the distance weight and the episode length,
\begin{equation}
  R_{\mathrm{success}} = m_s R_0, \quad
  R_{\mathrm{fail}} = -m_f R_0, \quad
  R_{\mathrm{timeout}} = -m_t R_0,
  \label{eq:terminal_bases}
\end{equation}
with $R_0 = w_{\mathrm{dist}}\, T_{\mathrm{episode}} / E_X$ and
the stage multipliers $m_s$, $m_f$ and $m_t$ listed in Table~\ref{tab:weights}.
The smoothness term is present in \eqref{eq:reward_total} at every stage but vanishes in Stage~1, where $w_{\mathrm{smoothness}} = 0$, which is the stage gating written explicitly in \eqref{eq:reward_shaper_combined}.
The three indicators $\mathbb{I}_{\mathrm{succ}}$, $\mathbb{I}_{\mathrm{fail}}$ and $\mathbb{I}_{\mathrm{tout}}$ are zero on every non-terminal step, so the terminal amount is added exactly once per episode.

\begin{table*}[!t]
  \renewcommand{\arraystretch}{2.0}
  \caption{Non-shaper reward components. Weights, the attitude onset fraction $c_{\mathrm{att}}$ and the roll limit vary by curriculum stage and are listed in Table~\ref{tab:weights}; the pitch limit and all other constants are stage invariant.}
  \label{tab:rewardcomps}
  \centering
  \resizebox{\textwidth}{!}{%
\begin{tabular}{l l p{6.4cm} p{3.2cm} p{3.8cm}}
  \toprule
  \textbf{Component} & \textbf{Symbol} & \textbf{Formula}
    & \textbf{Active when} & \textbf{Notes} \\
  \midrule
  Distance progress
    & $r_{\mathrm{dist}}$
    & $w_{\mathrm{dist}}\!\left(\gamma\Phi_{\mathrm{now}}
        - \Phi_{\mathrm{prev}}\right)$\newline
      $\Phi=\tfrac{1}{3}\sum_i\!\left(-\tfrac{|e_i|}{E_i}\right)$\newline
      $E_i=5.0\,\mathrm{m}$,\enspace$\gamma=0.999$
    & Every step
    & Potential-based shaping.
      Dominant gradient term. No $\times T_s$ per the discrete
      formulation. \\
  Hover / centring
    & $r_{\mathrm{hover}}$
    & $w_{\mathrm{hover}}\!\left[\prod_i e^{-\lambda_p|e_i|}\right]
        \!\left[\prod_i e^{-\lambda_{\mathrm{vs}}|V_i|}\right]T_s$\newline
      $w_{\mathrm{hover}}=0.65\,w_{\mathrm{dist}}$,\enspace
      $\lambda_p = 4.0\,\mathrm{m^{-1}}$,\enspace
      $\lambda_{\mathrm{vs}} = 2.5\,\mathrm{s\,m^{-1}}$
    & Inside success band only
    & Rewards tight position and low velocity simultaneously; the product
      form penalises partial convergence. The same decay constants form the
      settling multiplier $\kappa_{\mathrm{settle}}$ of \eqref{eq:ksettle}. \\
  Time penalty
    & $r_{\mathrm{time}}$
    & $-w_{\mathrm{time}}\,T_s$
    & Outside success band
    & Per-step cost that encourages prompt band entry. \\
  Attitude soft penalty
    & $r_{\mathrm{att}}$
    & $-w_{\mathrm{att}}\bigl[\max\!\left(0,\,\tfrac{|\phi|}{\phi_{\mathrm{lim}}}-c_{\mathrm{att}}\right)^{2}
        +\max\!\left(0,\,\tfrac{|\theta|}{\theta_{\mathrm{lim}}}-c_{\mathrm{att}}\right)^{2}\bigr]T_s$\newline
      $c_{\mathrm{att}}$ and $\phi_{\mathrm{lim}}$ by stage (Tables~\ref{tab:weights} and~\ref{tab:curriculum}),\enspace
      $\theta_{\mathrm{lim}}=10^\circ$ at every stage
    & When $|\phi|/\phi_{\mathrm{lim}}$ or $|\theta|/\theta_{\mathrm{lim}}$ exceeds
      $c_{\mathrm{att}}$ ($5^\circ$ on both axes at Stage~1)
    & Quadratic onset above threshold, applied independently to roll
      and pitch. $w_{\mathrm{att}}=500$ at every stage. \\
  Rate soft penalty
    & $r_{\mathrm{rate}}$
    & $-w_{\mathrm{rate}}\!\sum_{k\in\{p,q,r\}}
        \max\!\!\left(0,\,\tfrac{|\omega_k|}{\omega_{k,\mathrm{lim}}}
        -c_{\mathrm{rate}}\right)^{\!2}\!T_s$\newline
      $c_{\mathrm{rate}}=0.60$,\enspace
      $\omega_{k,\mathrm{lim}} = 5.0$, $4.0$, $2.0\,\mathrm{rad/s}$ for $p$, $q$, $r$
    & When $|\omega_k|/\omega_{k,\mathrm{lim}}$ exceeds $c_{\mathrm{rate}}$
    & Quadratic onset above threshold. Applied independently to roll,
      pitch, and yaw rates. \\
  \bottomrule
\end{tabular}%
}
\end{table*}

\begin{table}[!t]
  \renewcommand{\arraystretch}{1.25}
  \caption{Reward weights and terminal multipliers by curriculum stage (upper block) and stage-invariant reward constants (lower block). Weights carry units $\mathrm{s^{-1}}$ and multiply the step $T_s$ except $w_{\mathrm{dist}}$, which is a dimensionless gain on the normalised potential. The full step reward is multiplied by the global scale before it reaches the agent.}
  \label{tab:weights}
  \centering
  \resizebox{\columnwidth}{!}{%
  \begin{tabular}{l c c c c c}
    \toprule
    \textbf{Weight} & \textbf{S1} & \textbf{S2} & \textbf{S3} & \textbf{S4} & \textbf{S5} \\
    \midrule
    $w_{\mathrm{dist}}$        & 130 & 130 & 130 & 130 & 130 \\
    $w_{\mathrm{speed}}$       & 8   & 10  & 10  & 10  & 15  \\
    $w_{\mathrm{quality}}$     & 50  & 65  & 70  & 90  & 90  \\
    $w_{\mathrm{smoothness}}$  & 0   & 2   & 2   & 2   & 2   \\
    $w_{\mathrm{time}}$        & 6   & 6   & 6   & 3   & 3   \\
    $w_{\mathrm{att}}$         & 500 & 500 & 500 & 500 & 500 \\
    $w_{\mathrm{rate}}$        & 3   & 3   & 3   & 3   & 3   \\
    $c_{\mathrm{att}}$ (soft onset fraction) & 0.50 & 0.55 & 0.50 & 0.50 & 0.50 \\
    $m_s$ (success)            & 1.0 & 1.0 & 1.0 & 1.2 & 1.2 \\
    $m_f$ (failure)            & 0.5 & 0.5 & 0.5 & 0.8 & 0.8 \\
    $m_t$ (timeout)            & 0   & 0   & 0   & 0.5 & 0.5 \\
    \midrule
    \multicolumn{6}{l}{\textbf{Stage-invariant constants}} \\
    \multicolumn{6}{l}{$E_i = 5.0\,\mathrm{m}$, $\gamma = 0.999$, $T_{\mathrm{episode}} = 15\,\mathrm{s}$, $T_s = 0.01\,\mathrm{s}$} \\
    \multicolumn{6}{l}{$E_{\mathrm{tol}} = 0.25\,\mathrm{m}$, $W_{\mathrm{tol}} = 0.50\,\mathrm{m/s}$, dwell $0.8\,\mathrm{s}$, $c_{\mathrm{rate}} = 0.60$} \\
    \multicolumn{6}{l}{$\lambda_p = 4.0\,\mathrm{m^{-1}}$, $\lambda_{\mathrm{vs}} = 2.5\,\mathrm{s\,m^{-1}}$, $f_{\mathrm{settle}} = 0.5$, $f_{\mathrm{nav}} = 0.25$ \eqref{eq:ksettle}, \eqref{eq:knavmult}} \\
    \multicolumn{6}{l}{$R_{\mathrm{success}} = m_s\, w_{\mathrm{dist}}\, T_{\mathrm{episode}} / E_X$ (390 at S1 to S3, 468 at S4 and S5) \eqref{eq:rsuccess}} \\
    \multicolumn{6}{l}{$R_{\mathrm{fail}} = -m_f\, w_{\mathrm{dist}}\, T_{\mathrm{episode}} / E_X$, $R_{\mathrm{timeout}} = -m_t\, w_{\mathrm{dist}}\, T_{\mathrm{episode}} / E_X$} \\
    \multicolumn{6}{l}{global reward scale $0.01$} \\
    \bottomrule
  \end{tabular}}
\end{table}

Four of the seven weights are held fixed across the curriculum.
$w_{\mathrm{dist}}$, $w_{\mathrm{att}}$ and $w_{\mathrm{rate}}$ act on quantities that are normalised against fixed references, the $5\,\mathrm{m}$ potential scale and the attitude and rate limits, so a given fractional excursion carries the same cost at every stage.
$w_{\mathrm{att}} = 500$ is set high from Stage~1 so that attitude excursions beyond the soft onset are costly before the tilt limit is ever raised; the onset fraction $c_{\mathrm{att}}$ is relaxed only at Stage~2, the first stage at which the roll limit grows.
$w_{\mathrm{smoothness}}$ follows the schedule of Section~\ref{sec:reward}, zero at Stage~1 and set to $2$ from Stage~2 onward; at that weight a full $15\,\mathrm{s}$ episode at a smoothness score of $0.9$ accrues only $3$ units against the $390$ of a successful termination.
The two shaper weights that rise with the curriculum, $w_{\mathrm{quality}}$ from $50$ to $90$ and $w_{\mathrm{speed}}$ from $8$ to $15$, follow the growth of the tilt and roll limits (Table~\ref{tab:stage_ceilings}).
The normalised excess that the quality score measures is defined against the fixed action bound, so a given excess is the same velocity at every stage, but its consequence is not.
As the tilt limit rises, the platform's coupled tilt, thrust and attitude dynamics make an infeasible command produce larger and faster attitude transients (Section~\ref{sec:platform}), and the weight rises so that the cost of the same excess tracks its consequence.
The speed-utilisation weight rises for the complementary reason, to keep the plan an active positive reference and not only a ceiling as the envelope widens and the plan velocities become larger and more varied.
The Stage~4 and~5 changes to $w_{\mathrm{time}}$ and to the terminal multipliers address the length of the episodes at the $\pm 4$ and $\pm 5\,\mathrm{m}$ envelopes.
At those envelopes the per-step terms dominate a long episode, so the terminal signal is strengthened, the failure penalty raised and the timeout penalty made non-zero; the terminal outcome then stays decisive and the agent is not rewarded for loitering near the success band.
$w_{\mathrm{time}}$ was halved at the same transition, a value set empirically during Stage~4 training rather than derived from a stated mechanism.

\subsection{Classical Baseline}
\label{sec:ftlc_baseline}

The classical baseline, System~B, replaces the RL policy and the shaper with the position loop of the same FTLC design that serves as the inner loop of System~A. Its velocity reference is bounded to the same $\pm 5\,\mathrm{m/s}$ as the RL action, so that the two systems differ only in how the velocity reference is generated.
The FTLC is organised as two per-axis cascades.
The position cascade maps position error to a velocity reference (the outer loop, present in System~B only) and velocity error to an acceleration demand (the inner loop, shared by both systems). The attitude cascade, shared by both systems, maps attitude error to a body-rate reference and rate error to an angular-acceleration demand.
Every loop applies the same finite-time control law, taken from~\cite{Mahmood2025},
\begin{equation}
  y_j^{\mathrm{d}} = -k_j\,|e_j|^{\nu_j}\,\tanh\!\left(\Delta_j\,e_j\right),
  \label{eq:ftlc_law}
\end{equation}
where $e_j$ is the tracking error of loop $j$, signed so that the law drives the state toward its reference, $y_j^{\mathrm{d}}$ the output reference, $k_j > 0$ a convergence-rate gain, $0 < \nu_j < 1$ the fractional exponent that gives finite-time convergence, and $\Delta_j > 0$ the slope of the hyperbolic tangent that replaces the sign function to avoid chattering.
The settling-time bound that follows from this law is computable from $k_j$ and $\nu_j$ alone~\cite{Mahmood2025, Bhat2000}.
The velocity loop's acceleration demands are rotated into the body frame, clamped to the horizontal acceleration that the current pitch and roll leave available, saturated to the vehicle's acceleration limits and rate-limited at the per-axis jerk ceiling of \eqref{eq:jerk}.
The lateral demand then defines the roll reference for the attitude cascade; the pitch reference is zero in hover, and the cascade's outputs are saturated to the attitude, rate and angular-acceleration limits before the mixer.
The control-law structure and its proof are taken from~\cite{Mahmood2025}; the gains are not.
Each loop is parameterised by a natural frequency $\omega_{n,j}$, from which the gain follows as $k_j = \omega_{n,j}/\Delta_j$, and the inner loop of each cascade is assigned a higher natural frequency than its outer loop.
The natural frequencies, exponents and slopes were set for the tilt-rotor platform of Section~\ref{sec:platform} by iterative manual tuning in simulation, with the objective of stable, smooth arrival rather than minimum time to success.
No systematic gain optimisation was undertaken, since the controller is a fixed component of the architecture rather than a contribution of this work.
Table~\ref{tab:ftlc_gains} lists the values, which are identical in the two systems for every shared loop and are held fixed across the five curriculum stages.

System~A and System~B are evaluated at Stage~5 on one fixed evaluation set of $380$ episodes, identical for both systems.
It holds $200$ random-target episodes, with initial position errors drawn uniformly within $\pm 5\,\mathrm{m}$ per axis (minimum magnitude $1\,\mathrm{m}$), and $180$ fixed-direction episodes with a $5\,\mathrm{m}$ error along each signed axis direction ($30$ per direction). Episodes run at the Stage~5 tilt limit of $30^\circ$ for $15\,\mathrm{s}$ with ground-truth state, no wind and the nominal plant.
The set, including every episode's initial error and random seed, is generated once and passed unchanged to both systems; each result is accepted only if it carries the set's hash, so the comparison is paired episode by episode.
System~A is evaluated with the Stage~5 gate-pass policy of every training seed that reached the Stage~5 gate, one of five under the curriculum of Section~\ref{sec:training} (Section~\ref{sec:res_survival}), so its row is a single run; System~B is deterministic and is evaluated once.
Success is the primary metric, reported with a Wilson $95\%$ interval. Time to success is reported as the median with interquartile range over successful episodes. Terminal position error and terminal velocity are the mean absolute per-axis values over the final dwell window of each successful episode, reported as the median with interquartile range across the successful random-target episodes.
This is not a safety comparison.
The classical outer loop achieves command feasibility by controller design rather than through shaper enforcement, so safety-violation rates are not reported for System~B (Table~\ref{tab:stage5}), and the comparison concerns outer-loop task behaviour on an identical platform and inner loop.

\begin{table}[!t]
  \renewcommand{\arraystretch}{1.15}
  \caption{FTLC gains of the control law \eqref{eq:ftlc_law} for the twelve loops of the six per-axis cascades. $k$ is the convergence-rate gain, $\nu$ the finite-time exponent (written $\alpha$ in~\cite{Mahmood2025}) and {\mathversion{normal}$\Delta$} the hyperbolic-tangent slope; subscript 1 denotes the outer loop of each cascade and subscript 2 the inner loop. The position outer loop is used by System~B only; all other loops are shared by Systems~A and~B. Values were set by manual tuning in simulation and are fixed across the five curriculum stages.}
  \label{tab:ftlc_gains}
  \centering
  \resizebox{\columnwidth}{!}{%
  \begin{tabular}{l l c c c c c c}
    \toprule
    Cascade & Loop & $k_1$ & $\nu_1$ & $\Delta_1$ & $k_2$ & $\nu_2$ & $\Delta_2$ \\
    \midrule
    Position & $X$            & 0.8998 & 0.90 & 5.60 & 5.3991 & 0.90 & 5.60 \\
    Position & $Y$            & 0.6911 & 0.80 & 5.25 & 3.4554 & 0.80 & 5.25 \\
    Position & $Z$            & 1.3823 & 0.90 & 5.00 & 4.6077 & 0.50 & 6.00 \\
    Attitude & Roll $\phi$    & 0.7573 & 0.50 & 40.0 & 3.7865 & 0.30 & 40.0 \\
    Attitude & Pitch $\theta$ & 1.3356 & 0.50 & 35.0 & 6.6781 & 0.18 & 35.0 \\
    Attitude & Yaw $\psi$     & 0.3231 & 0.30 & 35.0 & 1.6157 & 0.28 & 35.0 \\
    \bottomrule
  \end{tabular}}
\end{table}

\section{Results and Discussion}
\label{sec:results}

Results are organised around six questions. Does the shaper enforce kinematic feasibility throughout training, do its signals drive the agent toward physics-consistent commands, does command smoothness develop before it is rewarded, does the combined system navigate safely and reliably across the curriculum, is the shaper necessary in both of its roles, and how does the combined system compare with the classical cascade? Evidence comes from the primary condition trained through the five curriculum stages, three reduced conditions trained at Stage~1, an enforcement-isolation campaign on frozen Stage~1 policies, and a classical comparison at Stage~5. Table~\ref{tab:conditions} defines the conditions. Every condition was trained with five seeds. Promotion between stages is survival-gated, as described in Section~\ref{sec:training}. A seed advances only if it passes the curriculum gate, so the number of runs at each stage is a result rather than a design choice, and it is printed wherever a statistic appears. Statistics across seeds are reported as median with interquartile range in figures and as mean, standard deviation (SD) and bootstrap 95\% confidence interval (CI) in tables only where at least three seeds are available; otherwise individual runs are shown. Training-time evaluations use freshly sampled targets at each checkpoint and are not matched across conditions; the enforcement-isolation and classical campaigns evaluate every policy on one fixed evaluation set and are matched.

\subsection{Curriculum Progression and Survival}
\label{sec:res_survival}

Table~\ref{tab:survival} records, for every condition and stage, the seeds attempted, the seeds that passed the gate and the episode at which they did so, and the rule that stopped every seed that did not pass. The primary condition passed the Stage~1 gate on four of five seeds, at episodes 2{,}250, 3{,}000, 3{,}250 and 5{,}250. These four runs were made under the earlier stopping rule and continued after their gate. Three of them had fallen to 34, 52 and 54\% random-target success by the end of their runs, at episodes 5{,}750 to 7{,}250, while the fourth, whose gate came last at episode 5{,}250, held 100\% to episode 6{,}000. The first-pass rule of Section~\ref{sec:trainrun} follows from this observation. The fifth seed reached 95\% random-target success at episode 500, then collapsed, and was stopped by the regression rule at episode 1{,}000 with the command quality on the $X$ axis at 0.16 and 71\% of steps clipped on that axis. At Stage~2 two of the four promoted seeds passed, at episodes 2{,}750 and 3{,}500. Of the two that did not, one reached 98\% random-target success at episode 5{,}250 and met every criterion except the fixed-direction time to success (11.0\,s against the 8.0\,s limit), then declined and reached the 10{,}000-episode budget. The other never adapted to the new envelope, stayed below 4\% success with 85 to 98\% of steps clipped, and was stopped by the performance guard at episode 4{,}500. Both surviving seeds passed Stages~3 and~4, at episodes 2{,}000 and 4{,}000, then 7{,}250 and 8{,}500. At Stage~5, the full $\pm 5$\,m envelope at 30$^\circ$ tilt, seed 0 passed at episode 8{,}000. Seed 4 reached 93.2\% random-target success at episode 8{,}000 against the 95\% threshold, never triggered the fixed-direction evaluation, and regressed from episode 9{,}000 until the performance guard stopped it at episode 12{,}250. The three reduced conditions did not pass the Stage~1 gate on any seed, so no run of theirs exists beyond Stage~1 by construction. The survival pattern, four, two, two, two and one seeds across the five stages, is therefore the first result of the paper. Every loss was by a pre-registered stopping rule, and the stage at which a seed was lost is part of what the later tables report.

\begin{figure*}[!t]
  \centering
  \includegraphics[width=\textwidth]{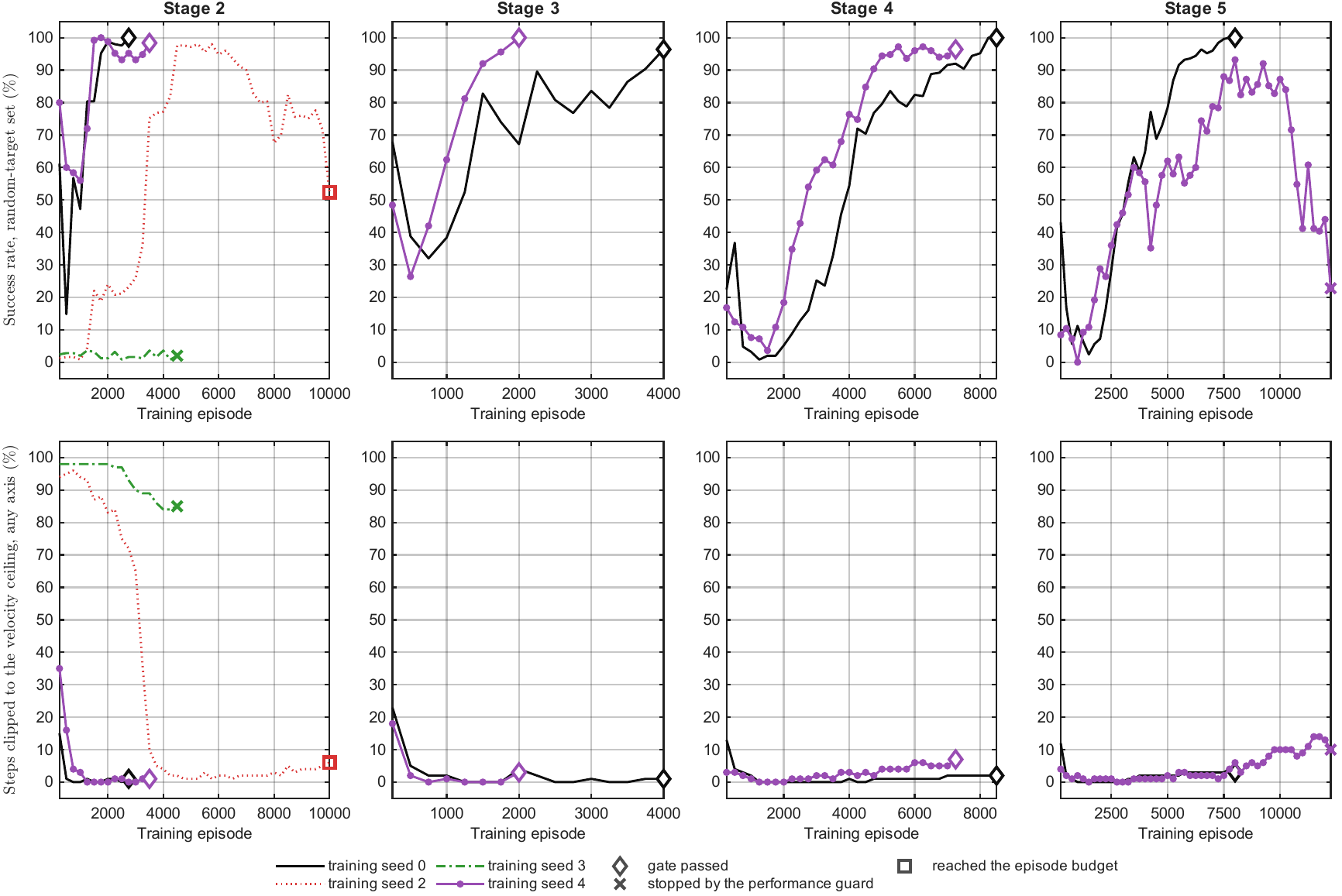}
  \caption{Full-shaper runs at Stages~2 to~5, one line per training seed, at the periodic evaluations. Top row: success rate on the random-target set. Bottom row: fraction of steps clipped to the velocity ceiling on any axis. Each panel spans its own stage's episode range. Every run is shown individually, four seeds at Stage~2 and two at each later stage, and no median or band is drawn; line style identifies the seed. Open diamond: curriculum gate passed. Cross: stopped by the performance guard. Square: reached the episode budget. Seeds absent at a stage did not pass an earlier gate (Table~\ref{tab:survival}).}
  \label{fig:stage_chain}
\end{figure*}

Fig.~\ref{fig:stage_chain} shows the random-target success rate and the fraction of steps clipped to the ceiling against episode for every primary-condition run at Stages~2 to~5, each starting from its own gate-pass policy of the previous stage with the actor transferred and the critics re-initialised. Every warm-started run dipped, and every run that went on to pass recovered from the dip. At Stage~4 both seeds fell from about 20\% success at the first evaluation to under 4\% by episode 1{,}250 to 1{,}500 before climbing to the gate; at Stage~5 seed 0 fell from 43\% to 2.4\% at episode 1{,}500. In every case the fraction of clipped steps was near zero throughout the dip, so the commands stayed feasible through the collapse; the agent reorganises its policy inside the limits for the larger envelope and then recovers. Two runs also regressed under continued training after a near pass, the Stage~2 seed from 98\% and the Stage~5 seed from 93\%, both with the clipped fraction rising again as success fell. The Discussion returns to this behaviour.

\begin{table*}[!t]
  \renewcommand{\arraystretch}{1.2}
  \caption{Curriculum survival. For every condition and stage attempted, the training seeds attempted, the seeds that passed the gate with the episode at which they did so, and the rule that stopped every seed that did not pass. The three reduced conditions were not attempted beyond Stage~1 because none of their seeds passed the Stage~1 gate. Stopping rules: the performance guard, the regression rule and the plateau rule of Section~\ref{sec:trainrun}, and the episode budget.}
  \label{tab:survival}
  \centering
  \resizebox{\textwidth}{!}{%
  \begin{tabular}{l c c c l p{6.2cm}}
    \toprule
    Condition & Stage & Attempted & Passed & Gate passed at episode (seed) & Seeds that did not pass \\
    \midrule
    Full shaper (EXP1) & 1 & 5 & 4 & 5{,}250 (0), 3{,}250 (2), 3{,}000 (3), 2{,}250 (4) & seed 1, regression rule at 1{,}000 \\
    No shaper (EXP2) & 1 & 5 & 0 & & seeds 0 to 4, plateau rule at 2{,}250 \\
    Signals only, no clipping (EXP2b) & 1 & 5 & 0 & & seeds 0 and 1, plateau rule at 2{,}250; seeds 2, 3 and 4, regression rule at 4{,}250, 4{,}750 and 5{,}750 \\
    Clipping only, no signals (EXP2c) & 1 & 5 & 0 & & seeds 0 to 4, episode budget at 10{,}000 \\
    Full shaper (EXP1) & 2 & 4 & 2 & 2{,}750 (0), 3{,}500 (4) & seed 2, episode budget at 10{,}000; seed 3, performance guard at 4{,}500 \\
    Full shaper (EXP1) & 3 & 2 & 2 & 4{,}000 (0), 2{,}000 (4) & \\
    Full shaper (EXP1) & 4 & 2 & 2 & 8{,}500 (0), 7{,}250 (4) & \\
    Full shaper (EXP1) & 5 & 2 & 1 & 8{,}000 (0) & seed 4, performance guard at 12{,}250 \\
    \bottomrule
  \end{tabular}}
\end{table*}

\subsection{Enforcement Activity During Training}
\label{sec:res_safety}

\begin{figure*}[!t]
  \centering
  \includegraphics[width=\textwidth]{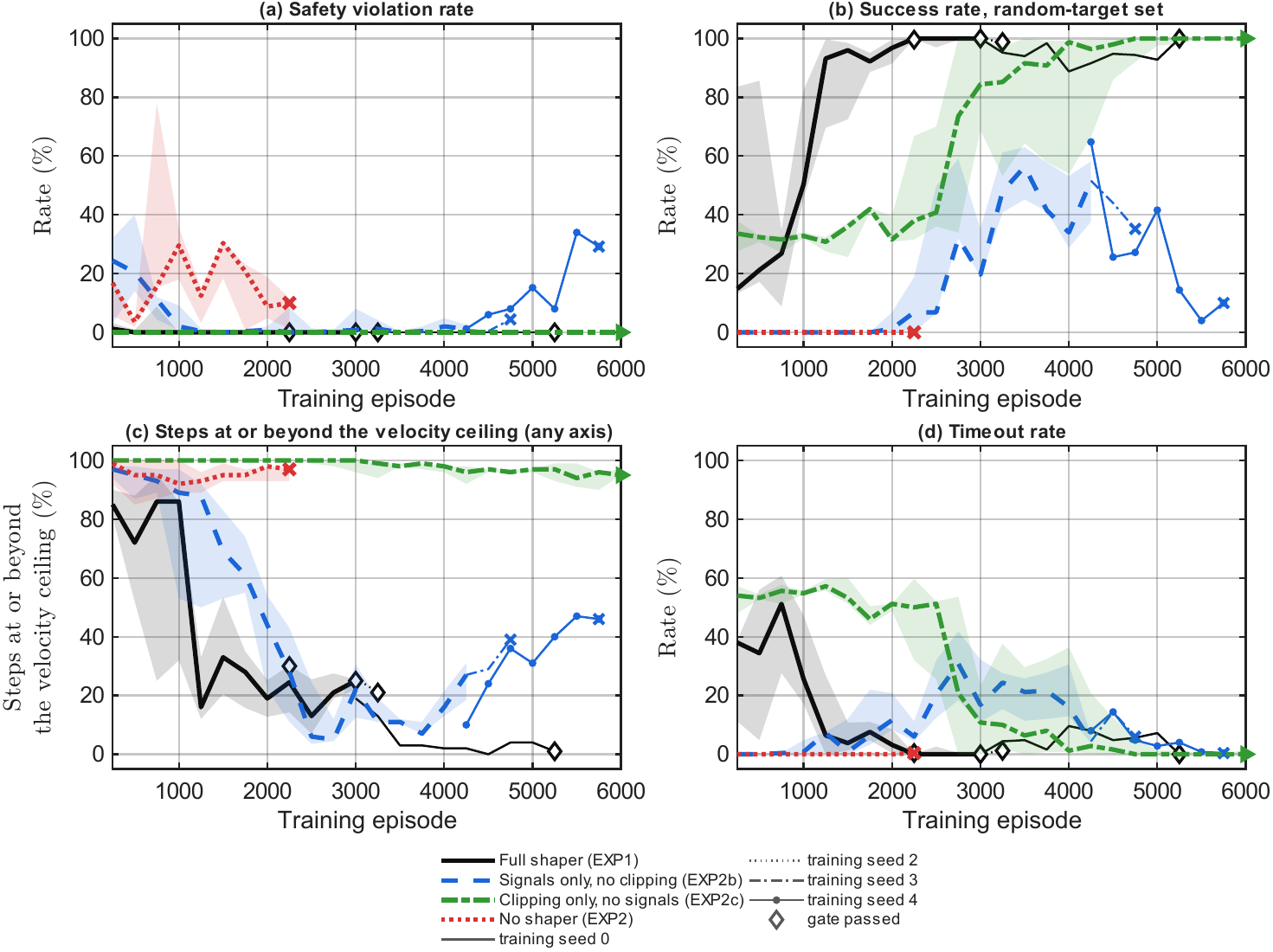}
  \caption{Stage~1 training arcs of the four conditions at the periodic evaluations (250 fresh random-target episodes every 250 training episodes), five seeds each, episodes 0 to 6{,}000 shown. (a) Safety violation rate, the fraction of evaluation episodes terminated for attitude, rate or overspeed; no-progress terminations, workspace exits and timeouts are counted separately. (b) Success rate on the random-target set. (c) Fraction of steps at or beyond the velocity ceiling on any axis, clipped to the ceiling for the conditions with enforcement (full shaper, clipping only) and exceeding it for those without (no shaper, signals only). (d) Timeout rate. Median with interquartile band where at least three seeds are available, individual training seeds otherwise (line style identifies the seed). Open diamond: curriculum gate passed. Cross: run stopped before passing the gate. Arrowhead: series continues beyond the plotted range. Each full-shaper run is plotted up to the episode at which it passed the gate; runs that did not pass are plotted to the episode at which they stopped.}
  \label{fig:training_arc}
\end{figure*}

Fig.~\ref{fig:training_arc} shows the Stage~1 training arcs of the four conditions, five seeds each, with the median and interquartile band where at least three seeds remain and individual seeds otherwise, each primary-condition seed drawn to its gate-pass episode. Three observations concern the enforcement role. First, clipping was heavy at the start of training and fell as the policy learned. At the first evaluation, episode 250, the primary condition's command was clipped on 45 to 97\% of steps on at least one axis across the five seeds, with the $X$ axis clipped on 43 to 77\% of steps in four seeds. By the gate the any-axis fraction was 1.6\% for seed 0 and 19 to 26\% for the other three passing seeds. Second, the infeasible-stop branch (Branch~B of Section~\ref{sec:scurve}) was selected on 13 to 29\% of steps on its most active axis at episode 250. At every gate-pass evaluation of the primary condition across all five stages it was selected on 2.7 to 7.5\% of steps on each episode's most active axis; averaged per axis over the evaluation, the $Z$ axis was the most frequent from Stage~2 onward, at 2.2 to 3.5\%. The branch remains in use at convergence because the platform continues to meet situations in which overshoot on an axis is momentarily unavoidable. Third, enforcement bounds the terminations that count against safety. The rates that follow are measured at the periodic evaluations of the policy under training, 250 fresh random-target episodes with the current policy every 250 training episodes; enforcement itself acts on every step of every training episode by construction. No rate termination and no hard-overspeed termination occurred in any of the 359 evaluations of the primary condition. Attitude terminations occurred early. Within the first 750 training episodes they reached 4.0, 3.2 and 8.8\% of evaluation episodes in three seeds, 0\% in the fourth, and 14.0\% at the collapse of the seed that did not pass. After episode 1{,}000 they were at most 2.0\% in any surviving run, and 0\% at every gate-pass evaluation. Without enforcement the same quantity reached 86\% (no shaper) and 77\% (signals only, no clipping) of episodes, while with enforcement but no signals (clipping only) it was 0\% in all 200 evaluations of that condition. The early attitude terminations of the full shaper, which the clipping-only condition did not show under the same enforcement, coincide with the phase in which the signals drive the policy toward the ceiling; this design does not separate that association from the closed-loop effects discussed in Section~\ref{sec:discussion}. Enforcement is therefore what keeps the executed command inside the plan, and the attitude terminations that remain early in training are of the closed-loop kind that the shaper does not certify (Section~\ref{sec:discussion}).

\subsection{Learning Signal Development}
\label{sec:res_signal}

\begin{figure*}[!t]
  \centering
  \includegraphics[width=\textwidth]{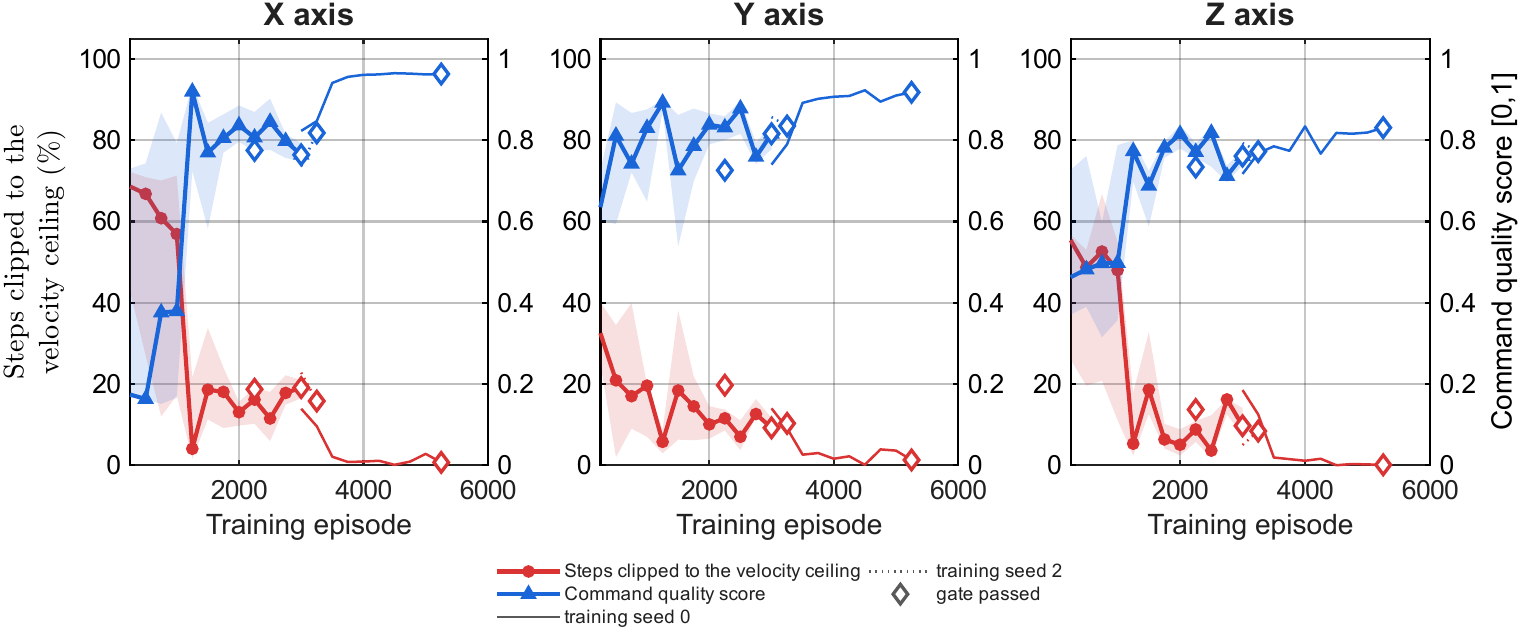}
  \caption{Co-resolution of clipping and command quality for the full shaper at Stage~1, one panel per axis, episodes 0 to 6{,}000. Circles (left axis): fraction of steps clipped to the velocity ceiling on that axis. Triangles (right axis): command quality score on that axis. Median with interquartile band where at least three seeds are available, individual training seeds otherwise. Open diamond: curriculum gate passed. On each axis the quality score rises at the checkpoints at which the clipped fraction falls.}
  \label{fig:coresolution}
\end{figure*}

Fig.~\ref{fig:coresolution} tracks, per axis, the fraction of steps clipped to the ceiling and the command quality score across Stage~1 training for the primary condition, five seeds. The two quantities move together and in opposite directions on the axis where the policy is furthest from the plan. For seed 0 the $Z$ axis was clipped on 57\% of steps at episode 250 with a quality score of 0.37 while the horizontal axes were already at 0.73. By episode 1{,}000 the $Z$-axis clipping had fallen to 0\% and its quality had risen to 0.84, and the three axes stayed within 0.83 to 0.96 thereafter. Seeds 2 and 3 show the same break on their own deficit axes. For seed 2 it came on the $X$ axis, clipped on 71 to 72\% of steps for six evaluations and then on 13\%, with quality rising from 0.17 to 0.81 between episodes 1{,}500 and 2{,}000; for seed 3 it came on the $X$ and $Z$ axes together, between episodes 1{,}000 and 1{,}250. Across the seeds the median any-axis clipping fraction fell from 0.85 at episode 250 to about 0.2 by episode 1{,}250, and the median minimum-axis quality rose from 0.17 to above 0.75 over the same window. At the gates the clipping fraction stood between 0.1 and 0.3 for three of the passing seeds and at 0.01 for seed 0, and the minimum-axis quality at 0.73 to 0.83. In every seed the break came on all three axes within one or two evaluations of each other. On the axis with the largest clipped fraction, the quality score rises at the same checkpoints at which the clipping falls, as both follow the excess of the raw command over the plan. The co-movement therefore records the policy bringing its commands to the plan on every axis within a few evaluations. That this happens only with the signals present is shown by the clipping-only condition of Section~\ref{sec:res_ablation}, whose commands stayed beyond the ceiling on 73 to 91\% of steps for the whole run.

Command smoothness, which enters the observation from Stage~1 and the reward only from Stage~2, was already high at the first evaluation and rose to the gate. Across the five Stage~1 seeds the smoothness score at episode 250 was 0.94 to 0.98, its minimum over the whole of Stage~1 was 0.92 (seed 4, episode 500), and at every Stage~1 gate pass it was 0.97 to 1.00 against a threshold of 0.80. In every later stage it never fell below 0.95 and stood at 0.999 or 1.000 at every gate pass. Smooth commands therefore preceded the smoothness reward. The Stage~1 ablations place the source. The clipping-only condition, which receives no smoothness signal, scored 0.92 to 0.99 at every evaluation and the no-shaper condition 0.47 to 0.95 and falling, so high smoothness accompanies enforcement rather than the observation signal.

\subsection{Navigation Performance}
\label{sec:res_nav}

Table~\ref{tab:stage1_frozen} reports the four Stage~1 gate-pass policies of the primary condition evaluated with enforcement active on one fixed evaluation set of 200 random-target and 180 fixed-direction episodes, the same set used for the enforcement-isolation campaign of Section~\ref{sec:res_enforcement}. Random-target success was 99.5 to 100\% (mean 99.8\%, 95\% CI 99.5 to 100) and fixed-direction success 100\% for all four, with median time to success 5.9\,s (5.6 to 6.2\,s across the four policies). Terminal position error was 0.09, 0.09 and 0.006\,m on $X$, $Y$ and $Z$ (medians across the four policies of each policy's median over its successful episodes) and terminal velocity 0.07, 0.18 and 0.03\,m/s. No attitude, rate or overspeed termination occurred in the 1{,}520 episodes. The command was clipped on 1.6, 18.7, 25.8 and 26.0\% of steps for the four policies on the random-target set, ordered by the number of episodes each had trained before its gate, a dependence that Section~\ref{sec:res_enforcement} tests directly.

At the top of the curriculum, the Stage~5 gate-pass policy of seed 0 succeeded on 100\% of both evaluation sets at its gate evaluation on the $\pm 5$\,m envelope at 30$^\circ$ tilt, a different evaluation set from that of Table~\ref{tab:stage5}, with median time to success 9.2\,s on random targets and 9.9\,s on fixed directions and no safety termination. The command was clipped on 0.2, 0.1 and 3.0\% of steps, smoothness was 1.000, minimum-axis quality 0.875, and terminal velocity 0.016, 0.050 and 0.015\,m/s. The matched comparison with the classical cascade is in Section~\ref{sec:res_baseline}.

\begin{table}[!t]
  \renewcommand{\arraystretch}{1.15}
  \caption{Full shaper at Stage~1 on the fixed evaluation set (200 random-target and 180 fixed-direction episodes, identical for every policy), $n = 4$ gate-pass policies (training seeds 0, 2, 3 and 4), enforcement active. Across the four policies: median [Q1, Q3] and mean (SD). Each policy's value is its rate over all its episodes, or its median over its successful episodes for time to success and the terminal errors; terminal position error and terminal velocity are the mean absolute values over the dwell window of each episode, on the random-target set only. Safety violation rate: episodes terminated for attitude, rate or overspeed. No safety violation, no-progress termination or workspace exit occurred for any policy on either set.}
  \label{tab:stage1_frozen}
  \centering
  \resizebox{\columnwidth}{!}{%
  \begin{tabular}{l l c c}
    \toprule
    Set & Metric & Median [Q1, Q3] & Mean (SD) \\
    \midrule
    Random & Success rate (\%) & 99.8 [99.5, 100] & 99.8 (0.3) \\
    Random & Time to success (s) & 5.91 [5.79, 6.00] & 5.89 (0.24) \\
    Random & Terminal position error $X$ (m) & 0.091 [0.067, 0.116] & 0.092 (0.039) \\
    Random & Terminal position error $Y$ (m) & 0.090 [0.079, 0.107] & 0.095 (0.028) \\
    Random & Terminal position error $Z$ (m) & 0.006 [0.004, 0.011] & 0.009 (0.009) \\
    Random & Terminal velocity $X$ (m/s) & 0.068 [0.059, 0.080] & 0.071 (0.016) \\
    Random & Terminal velocity $Y$ (m/s) & 0.181 [0.126, 0.239] & 0.183 (0.084) \\
    Random & Terminal velocity $Z$ (m/s) & 0.028 [0.016, 0.040] & 0.029 (0.019) \\
    Random & Timeouts (\%) & 0.25 [0, 0.5] & 0.25 (0.29) \\
    Random & Steps clipped, any axis (\%) & 22.3 [14.4, 25.9] & 18.0 (11.5) \\
    Fixed & Success rate (\%) & 100 [100, 100] & 100 (0) \\
    Fixed & Time to success (s) & 6.09 [5.88, 6.44] & 6.23 (0.48) \\
    Fixed & Timeouts (\%) & 0 [0, 0] & 0 (0) \\
    Fixed & Steps clipped, any axis (\%) & 12.5 [9.5, 14.4] & 11.4 (6.1) \\
    \bottomrule
  \end{tabular}}
\end{table}

\subsection{Necessity of the Shaper}
\label{sec:res_ablation}

The three reduced conditions decompose the two roles. The contrast between no shaper and signals only isolates the learning signal; the contrast between signals only and the full shaper isolates enforcement; clipping only isolates enforcement without the signals. Table~\ref{tab:ablation_stage1} gives, per condition, the gate outcome and the evaluation statistics at each seed's final basis (its gate-pass evaluation, or its stopping evaluation marked with the rule that stopped it), with per-seed values where fewer than three seeds share a basis.

Without the shaper, no seed learned the task. Random-target success never exceeded 1.2\% on any of the five seeds, every run was stopped by the plateau rule at episode 2{,}250, and the terminations at the stop were no-progress on 17 to 88\% of episodes, workspace exit on 1 to 83\%, and attitude on 0 to 41\%. This is the floor against which the other conditions are read.

With the signals but without enforcement, the outcome differed across seeds and no seed passed. One seed kept commanding beyond the ceiling on 86 to 100\% of steps for its whole run, incurred attitude terminations on 5 to 77\% of evaluation episodes, never completed an episode and was stopped by the plateau rule at episode 2{,}250. One seed brought its demand under the ceiling by withdrawing authority, with no-progress terminations on 84\% of episodes and no success at the same stop. Three seeds brought their demand under the ceiling and succeeded transiently, reaching 56, 93 and 65\% random-target success at episodes 3{,}500, 2{,}500 and 4{,}250 with the over-ceiling fraction at 0.11, 0.01 and 0.10. They then drifted back above the ceiling, with attitude terminations returning on up to 34\% of episodes, and were stopped by the regression rule at episodes 4{,}250, 4{,}750 and 5{,}750. The signals alone neither keep the executed command inside the limits nor hold a policy that has found them there.

With enforcement but without the signals, every seed learned to succeed and none passed the gate. Random-target success reached 96 to 100\% on all five seeds, with no safety termination in any of the 200 evaluations. Yet the command exceeded the ceiling on 73 to 91\% of steps on the $X$ axis at the final evaluation, the any-axis fraction was 0.89 to 0.97, and the minimum-axis command quality was 0.39 to 0.48 against the gate's 0.70. Every run reached the 10{,}000-episode budget failing only the clipped-step and command-quality criteria. Enforcement made these policies safe and successful during training without making them feasible; they succeed because enforcement does the work on most steps, which Section~\ref{sec:res_enforcement} confirms by removing it.

The primary condition, with both roles, is the only one that passed the gate, on four of five seeds, with 1.6 to 26\% of steps clipped at the gate and command quality of 0.73 to 0.83. Over all five seeds at their final basis, random-target success averaged 80.8\% (SD 42.0, 95\% CI 43.1 to 99.9), the dispersion coming entirely from the seed stopped by the regression rule at episode 1{,}000 with 5.6\% success. This is the one statistic in the section that includes a seed that did not pass; the median over the five seeds, 99.6\%, and the fixed-evaluation-set statistics of the four gate-pass seeds (Table~\ref{tab:stage1_frozen}) describe the passing policies. Both roles are therefore jointly necessary. Enforcement without the signals gives safety during training but not feasibility; the signals without enforcement give neither reliably; the two together give a policy that is safe while it learns and feasible when it has learned.

\begin{table*}[!t]
  \renewcommand{\arraystretch}{1.15}
  \caption{Stage~1 training-time outcome of the four conditions, five seeds each, at the periodic evaluations. Each seed contributes its evaluation at the curriculum gate it passed or, if it did not pass, its evaluation at the episode at which its run stopped; the mean, SD and 95\% CI therefore include seeds that did not pass, and $n = 5$ for every cell. For each metric the first line is the median [Q1, Q3] across the five seeds and the second the mean (SD) with the bootstrap percentile 95\% CI of the mean (10,000 resamples). Rates are percentages of the 250 evaluation episodes; the safety violation rate counts episodes terminated for attitude, rate or overspeed. Fixed-direction success is evaluated only at a gate-pass evaluation and is 100\% for the four passing seeds of the full shaper.}
  \label{tab:ablation_stage1}
  \centering
  \setlength{\tabcolsep}{4pt}
  \begin{tabular}{l l c c c c}
    \toprule
    & & Full shaper (EXP1) & No shaper (EXP2) & Signals only (EXP2b) & Clipping only (EXP2c) \\
    Metric (\%) & Statistic & 4 of 5 passed & 0 of 5 passed & 0 of 5 passed & 0 of 5 passed \\
    \midrule
    Success, random-target & median [Q1, Q3] & 99.6 [98.8, 100] & 0.0 [0.0, 0.0] & 10.0 [0.0, 23.6] & 100 [100, 100] \\
    & mean (SD), CI & 80.8 (42.0), [43.1, 99.9] & 0.2 (0.4), [0.0, 0.5] & 13.8 (15.4), [2.0, 25.8] & 99.2 (1.8), [97.6, 100] \\
    Safety violation & median [Q1, Q3] & 0.0 [0.0, 0.0] & 10.0 [1.2, 11.6] & 8.4 [4.4, 29.2] & 0.0 [0.0, 0.0] \\
    & mean (SD), CI & 2.8 (6.3), [0.0, 8.4] & 12.7 (16.5), [2.5, 27.0] & 21.7 (25.0), [5.1, 44.1] & 0.0 (0.0), [0.0, 0.0] \\
    No-progress termination & median [Q1, Q3] & 0.0 [0.0, 0.0] & 81.6 [57.6, 86.4] & 52.4 [42.8, 55.6] & 0.0 [0.0, 0.0] \\
    & mean (SD), CI & 11.0 (24.5), [0.0, 32.9] & 66.2 (30.2), [39.3, 86.2] & 51.2 (23.0), [33.4, 69.7] & 0.5 (1.1), [0.0, 1.4] \\
    Workspace exit & median [Q1, Q3] & 0.0 [0.0, 0.0] & 4.4 [3.6, 9.6] & 4.8 [2.8, 16.8] & 0.0 [0.0, 0.0] \\
    & mean (SD), CI & 0.0 (0.0), [0.0, 0.0] & 20.4 (35.2), [2.8, 52.1] & 10.6 (10.7), [2.9, 19.8] & 0.0 (0.0), [0.0, 0.0] \\
    Timeout & median [Q1, Q3] & 0.4 [0.0, 1.2] & 0.4 [0.0, 0.8] & 3.2 [0.4, 4.4] & 0.0 [0.0, 0.0] \\
    & mean (SD), CI & 5.4 (11.3), [0.1, 15.6] & 0.6 (0.7), [0.1, 1.1] & 2.8 (2.6), [0.9, 4.8] & 0.3 (0.7), [0.0, 1.0] \\
    \bottomrule
  \end{tabular}
\end{table*}

\begin{figure*}[!t]
  \centering
  \includegraphics[width=\textwidth]{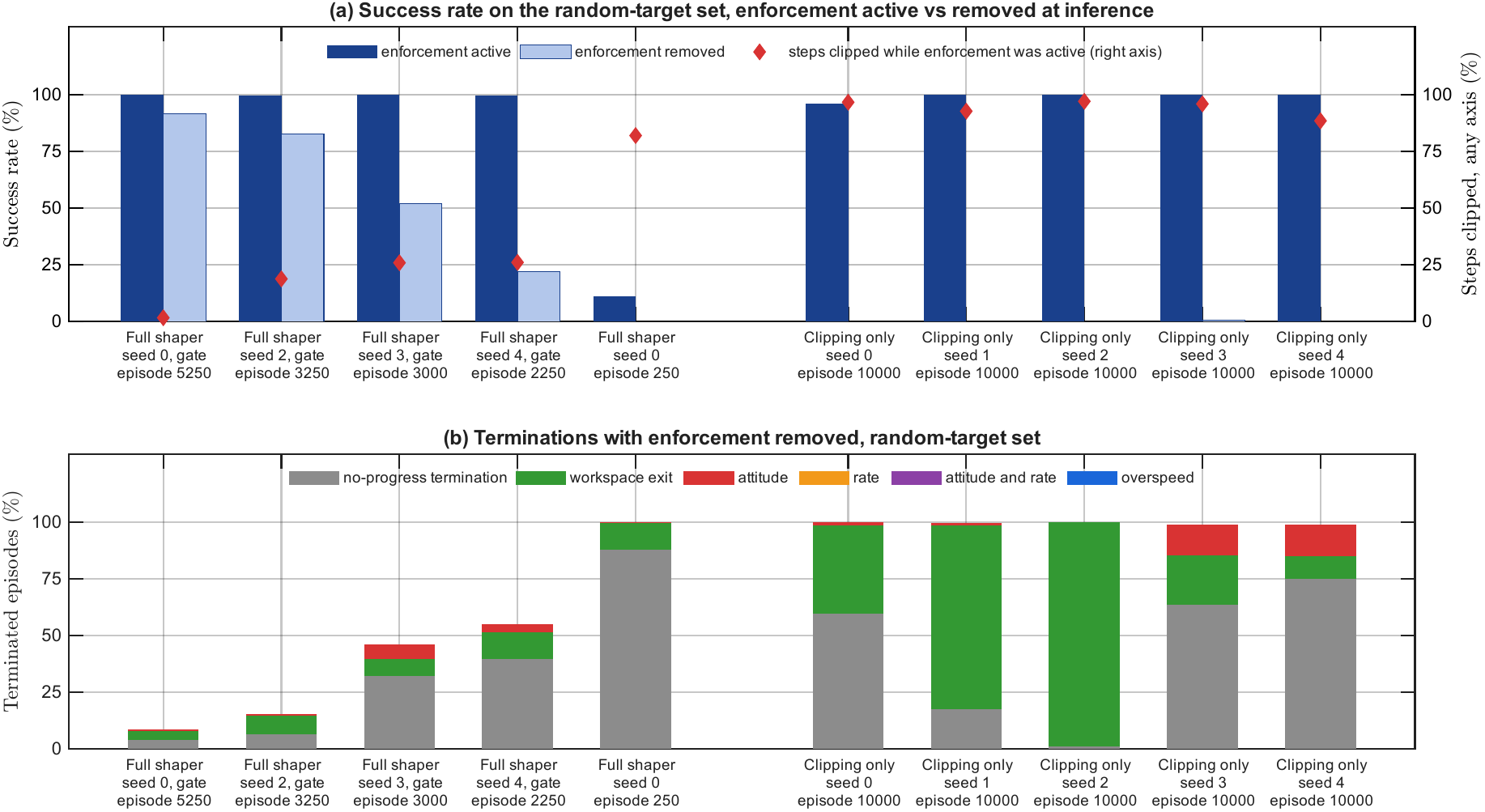}
  \caption{Enforcement isolation on the ten frozen Stage~1 policies of Table~\ref{tab:enforcement}. (a) Success rate on the random-target set with enforcement active (dark bars) and removed at inference, so that the raw command reaches the inner loop unclipped (light bars). Diamonds, right axis: the same policy's fraction of steps clipped on any axis in its enforcement-active evaluation, that is, how much it relied on enforcement before enforcement was removed. (b) Terminations with enforcement removed on the random-target set, by category. Single evaluation runs on one fixed evaluation set; no interval is drawn.}
  \label{fig:enforcement}
\end{figure*}

\label{sec:res_enforcement}
To separate what the trained policy has learned from what enforcement supplies, ten frozen Stage~1 policies were each evaluated twice on the fixed evaluation set, with enforcement active and with enforcement removed at inference while every observation signal remained in place (Table~\ref{tab:enforcement}, Fig.~\ref{fig:enforcement}). For the four gate-pass policies of the primary condition, removing enforcement reduced random-target success from 100, 99.5, 100 and 99.5\% to 91.5, 82.5, 52.0 and 22.0\%, in the order of the training each received before its gate (5{,}250, 3{,}250, 3{,}000 and 2{,}250 episodes). The size of the loss follows the fraction of steps clipped with enforcement active (1.6, 18.7, 25.8 and 26.0\%). The fixed-direction set behaved the same way (100, 83.3, 50.0 and 16.7\%). The failures without enforcement were mostly no-progress terminations and workspace exits, with attitude terminations on 0.5 to 6.5\% of episodes; no rate or overspeed termination occurred. The earliest checkpoint of seed 0, at episode 250, fell from 11 to 0\%. For the five clipping-only policies, which had reached 96 to 100\% success with 89 to 97\% of steps clipped, removing enforcement reduced success to 0 to 0.5\%, with 60 to 99\% of episodes ending in no-progress or workspace exit and attitude terminations on up to 14\%. Three conclusions follow. Enforcement is still load-bearing for every gate-pass policy, and the dependence on it decreases with training before the gate rather than vanishing at the gate. The clipping-only policies had learned nothing about the limits; their success came from enforcement. And the clipped fraction with enforcement active is a usable predictor of a policy's dependence on it, which is the quantity the curriculum gate already bounds. With four primary-condition policies at one stage on one evaluation set this ordering is reported as an observation; no relation is fitted to it.

\begin{table*}[!t]
  \renewcommand{\arraystretch}{1.15}
  \caption{Enforcement isolation on ten frozen Stage~1 policies, each evaluated on the fixed evaluation set (200 random-target and 180 fixed-direction episodes) with enforcement active and with enforcement removed at inference. Success rates are percentages of the set; the clipped-step fractions are with enforcement active, per axis, on the random-target set; the termination columns are percentages of random-target episodes with enforcement removed. No rate or overspeed termination occurred in any arm.}
  \label{tab:enforcement}
  \centering
  \resizebox{\textwidth}{!}{%
  \begin{tabular}{l c c c c c c c c c c c}
    \toprule
    & & \multicolumn{2}{c}{Success, random (\%)} & \multicolumn{2}{c}{Success, fixed (\%)} & \multicolumn{3}{c}{Steps clipped, active (\%)} & \multicolumn{3}{c}{Terminations, removed (\%)} \\
    \cmidrule(lr){3-4}\cmidrule(lr){5-6}\cmidrule(lr){7-9}\cmidrule(lr){10-12}
    Policy & Episode & Active & Removed & Active & Removed & $X$ & $Y$ & $Z$ & No-progress & Workspace & Attitude \\
    \midrule
    Full shaper, seed 0 (gate) & 5{,}250 & 100 & 91.5 & 100 & 100 & 0.8 & 1.5 & 0.1 & 4.0 & 4.0 & 0.5 \\
    Full shaper, seed 2 (gate) & 3{,}250 & 99.5 & 82.5 & 100 & 83.3 & 14.9 & 7.1 & 5.4 & 6.5 & 8.0 & 1.0 \\
    Full shaper, seed 3 (gate) & 3{,}000 & 100 & 52.0 & 100 & 50.0 & 20.6 & 10.5 & 13.0 & 32.0 & 7.5 & 6.5 \\
    Full shaper, seed 4 (gate) & 2{,}250 & 99.5 & 22.0 & 100 & 16.7 & 16.2 & 16.6 & 12.7 & 39.5 & 12.0 & 3.5 \\
    Full shaper, seed 0 (earliest) & 250 & 11.0 & 0.0 & 33.3 & 0.0 & 40.5 & 33.0 & 58.6 & 88.0 & 11.5 & 0.5 \\
    Clipping only, seed 0 & 10{,}000 & 96.0 & 0.0 & 83.3 & 0.0 & 90.9 & 46.5 & 58.0 & 59.5 & 39.0 & 1.5 \\
    Clipping only, seed 1 & 10{,}000 & 100 & 0.0 & 100 & 0.0 & 80.8 & 61.9 & 53.3 & 17.5 & 81.0 & 1.0 \\
    Clipping only, seed 2 & 10{,}000 & 100 & 0.0 & 100 & 0.0 & 84.3 & 61.6 & 82.2 & 1.0 & 99.0 & 0.0 \\
    Clipping only, seed 3 & 10{,}000 & 100 & 0.5 & 100 & 0.0 & 85.0 & 46.4 & 52.0 & 63.5 & 22.0 & 13.5 \\
    Clipping only, seed 4 & 10{,}000 & 100 & 0.0 & 100 & 0.0 & 73.0 & 28.7 & 59.7 & 75.0 & 10.0 & 14.0 \\
    \bottomrule
  \end{tabular}}
\end{table*}

\subsection{Comparison with the Classical Cascade}
\label{sec:res_baseline}

Table~\ref{tab:stage5} compares System A, the reinforcement learning (RL) outer loop with the shaper and the Finite Time Lyapunov Control (FTLC) inner loop, with System B, the FTLC cascade, on one fixed evaluation set at Stage~5. The inner loop is identical in both; the comparison isolates the outer loop. System A is represented by the Stage~5 gate-pass policy of the one seed that passed the Stage~5 gate, so its row is a single run, as is System B's, and success rates carry Wilson intervals over their own episodes only. The comparison is therefore a single-chain case study. It sets one trained policy against one tuned controller on one evaluation set and does not establish statistically generalisable equivalence between the two approaches. Random-target success was 100\% for System A (98.1 to 100) and 98.5\% for System B (95.7 to 99.5); fixed-direction success was 100\% for both. System B reached the success band sooner, with median time to success 5.7\,s against 8.6\,s on random targets and 5.9\,s against 9.9\,s on fixed directions. Both systems are judged by the same success test, including its 0.8\,s dwell. Time to success is reported for completeness and not as a ranking quantity; the FTLC gains were tuned for stable, smooth arrival rather than minimum time (Table~\ref{tab:ftlc_gains}), and the RL agent was trained against the curriculum gate's time-to-success limit, not to minimise it. Terminal position error was smaller for System A on $X$ and $Z$ (0.015 and 0.002\,m against 0.081 and 0.048\,m) and larger on $Y$ (0.187 against 0.109\,m), all inside the 0.25\,m band. Terminal velocity was 0.012, 0.049 and 0.016\,m/s for System A and 0.093, 0.106 and 0.019\,m/s for System B. For this one policy on this evaluation set, the two outer loops are at parity on the success criterion, and both systems arrive with terminal velocity inside the tolerance on every axis. No ranking is drawn from this table; its purpose is to show that the shaped RL outer loop reaches the envelope the cascade reaches, on the same episodes, with the same inner loop.

A reward variant with an explicit terminal velocity penalty was also trained at Stage~5. The variant adds to the terminal success reward a penalty proportional to the mean absolute velocity over the dwell window, averaged over the three axes and normalised by $W_{\mathrm{tol}}$, bounded at one quarter of $R_{\mathrm{success}}$, with its weight fixed before training. It was trained on the one seed that reached the Stage~5 gate, from the same Stage~4 policy as the primary run, passed the gate at episode 12{,}500 against 8{,}000 for the primary run, and was evaluated on the evaluation set of Table~\ref{tab:stage5}. Random-target success was 98.5\% (95.7 to 99.5) against 100\% for the primary policy, and terminal velocity was 0.015, 0.100 and 0.034\,m/s on $X$, $Y$ and $Z$ against 0.012, 0.049 and 0.016\,m/s. No reduction in terminal velocity was observed, and one pair of runs supports no further inference. Both systems of Table~\ref{tab:stage5} already arrive with terminal velocity inside the tolerance on every axis, so the penalty had no gap between them to close.

\begin{table*}[!t]
  \renewcommand{\arraystretch}{1.15}
  \caption{Stage~5 comparison of System~A (RL outer loop with the shaper, FTLC inner loop) and System~B (FTLC cascade) on one fixed evaluation set (200 random-target and 180 fixed-direction episodes within $\pm 5$\,m at $30^\circ$ tilt), single runs. Success rates carry 95\% Wilson intervals over their own episodes. Time to success and the terminal errors are medians (interquartile range) over successful episodes; terminal position error and terminal velocity are the mean absolute values over the dwell window of each episode, on the random-target set. No safety violation column is given, since System~B achieves command feasibility by controller design (Section~\ref{sec:ftlc_baseline}). The table is a single-chain case study framed as parity on these episodes; no ranking is drawn and statistical equivalence is not established.}
  \label{tab:stage5}
  \centering
  \resizebox{\textwidth}{!}{%
  \begin{tabular}{l c c c c c c}
    \toprule
    & \multicolumn{2}{c}{Success (\%) [95\% Wilson]} & \multicolumn{2}{c}{Time to success (s)} & Terminal position error (m) & Terminal velocity (m/s) \\
    \cmidrule(lr){2-3}\cmidrule(lr){4-5}
    System & Random & Fixed & Random & Fixed & $X$ / $Y$ / $Z$ & $X$ / $Y$ / $Z$ \\
    \midrule
    A, TD3 with the action shaper & 100.0 [98.1, 100.0] & 100.0 [97.9, 100.0] & 8.58 (7.54 to 11.20) & 9.86 (8.45 to 13.88) & 0.015 / 0.187 / 0.002 & 0.012 / 0.049 / 0.016 \\
    B, FTLC cascade & 98.5 [95.7, 99.5] & 100.0 [97.9, 100.0] & 5.65 (5.15 to 5.99) & 5.93 (4.94 to 6.85) & 0.081 / 0.109 / 0.048 & 0.093 / 0.106 / 0.019 \\
    \bottomrule
  \end{tabular}}
\end{table*}

\subsection{Discussion}
\label{sec:discussion}

The six questions posed at the start of this section receive consistent answers. Enforcement was active at every step by construction and, at the periodic evaluations, clipped the command heavily at first, on 1.6 to 26\% of steps at the Stage~1 gates and on a few percent at the top of the curriculum. At those evaluations it confined the terminations that count against safety to under 10\% of evaluation episodes in the surviving Stage~1 runs, 14\% at the collapse of the seed that did not pass, and to zero at every gate while the policies without it terminated on attitude limits on up to 86\% of evaluation episodes. The signals moved the policy toward the plan on the axis the shaper identified, at the same checkpoints the clipping released. Smoothness was present before it was rewarded, with or without the observation signal, wherever enforcement was active. The combined system passed every stage of the curriculum on at least one seed. One chain reached the full envelope, where it was at parity with the classical cascade on identical episodes as a single-chain case study. Neither role is sufficient alone. Four points of interpretation follow, then the limitations.

\noindent\textbf{Training dynamics.} Every warm-started stage opened with a collapse, every run that passed recovered from it, and the depth of the collapse grew with the envelope, from a dip to about 30\% success at Stage~3 to under 4\% at Stages~4 and~5. The collapse is the expected consequence of the transfer rule of Section~\ref{sec:trainrun}; the actor arrives trained but the critics are re-initialised, so the first updates follow value estimates that have not yet learned the new stage's reward and envelope, and the actor is pulled away from its transferred behaviour until the critics catch up. The change of envelope and ceiling also shifts the observation distribution the transferred actor was trained on, and the runs do not separate the two effects, since no stage was run with the critics transferred. The clipping fraction stayed near zero through these dips, so the policy stayed inside the limits through the dip; it was reorganising, under fresh critics, for a task whose geometry had changed. This is why the plateau and regression heuristics of the Stage~1 stopping rule are disabled for the warm-started stages. Under those heuristics both Stage~4 runs would have been stopped within their first 1{,}500 episodes. Two runs also regressed after a near pass, the Stage~2 seed from 98\% and the Stage~5 seed from 93\%, in both cases with the clipped fraction rising as success fell and the performance guard or the budget ending the run. Continued training past a near pass can degrade the policy on this task, which is one reason the reported agent is the gate-pass checkpoint and no fixed training budget is used.

\noindent\textbf{The infeasible-stop branch persists at convergence.} Branch~B was selected on 2.7 to 7.5\% of steps on each episode's most active axis at every gate-pass evaluation across the five stages, with the $Z$ axis the most frequent. A converged policy still meets situations in which overshoot on an axis is momentarily unavoidable, because the plan is recomputed every step from the current state and a feasible command on one step can become infeasible on the next when another axis's deceleration claims the shared vertical authority. Residual approach speed inside the success band, where the feasible-stop ceiling has fallen to zero, selects the branch as well, and the gate evaluations do not record where along the approach the selections occur. The branch's persistence is evidence that the recovery path is a necessary and regularly used part of the mechanism. Whether the policy continues to issue infeasible commands is measured by the clipping fraction, which is an order of magnitude smaller on most axes at the gate.

The signals-only result (EXP2b) functions as an internal analogue to two established families of penalty-based safe reinforcement learning, and the analogy needs to be stated precisely given the absence of a literal external baseline.
With clipping disabled and all observation and reward signals active, EXP2b reproduces the structural condition that Pizarro Bejarano et al.~\cite{Bejarano2025} obtain by applying their correction penalty (PC) without their action filtering (FA). The reward is penalised by the magnitude of the correction a safety filter would have applied, while the action executed on the system remains the unfiltered command.
It is a looser, directional analogue of Saut\'{e} RL~\cite{Sootla2022}, whose safety-budget signal is cumulative and episode-level rather than the per-step, per-axis quality penalty used here.
Pizarro Bejarano et al. state explicitly that this configuration does not enforce safety during training and offers no guarantee that the converged policy will always produce safe actions, a caveat their own penalty-only ablation supports with a reduced but non-zero constraint-violation rate.
On this platform the same absence of enforcement produced three outcomes across five seeds, none of which met the Stage~1 gate (Section~\ref{sec:res_ablation}), namely a policy that never brought its command under the ceiling, a policy that did so by withdrawing authority and never completed an episode, and three policies that found the limits, succeeded transiently and drifted back above them.
The signals alone therefore neither keep the executed command inside the limits nor hold a policy that has found them there.
This is a more severe consequence than the reduced but non-zero violation rate Pizarro Bejarano et al.\ report for the corresponding condition. The difference is most likely due to the two platforms' task structures and does not point to a different underlying mechanism; what both results share is the absence of any safety guarantee once enforcement is removed, which is the property this paper's necessity claim rests on.
The no-shaper condition (EXP2) supplies the complementary control against which any such external baseline would itself be compared; its failure to learn on any of five seeds (Section~\ref{sec:res_ablation}) establishes the floor the ablation pair brackets.
Neither a correction-penalised model predictive safety filter nor a Saut\'{e}-style budgeted baseline has been implemented on this platform, and no head-to-head performance comparison against either is claimed.
Together, EXP2 and EXP2b bound the necessity claim internally, a claim Pizarro Bejarano et al.'s own stated limitation for the same structural condition corroborates rather than duplicates.
Confirming it against an external safe-RL implementation on this platform remains future work, and the absence of that baseline is a limitation of this paper, listed below.

The shaper's guarantee is kinematic in scope. The ceiling of Section~\ref{sec:scurve} is built from the braking acceleration the thrust geometry can generate at the stage's tilt and roll limits, the jerk limit that ties its build-up to the actuator time constant, and, in the infeasible-stop branch, a first-order lag factor for the inner loop's response. A constant factor $\kappa_{\mathrm{s}} = 0.95$ reserves a fixed share of the ceiling for mismatch that does not scale with speed. Kinematic stop-feasibility, the property that a vehicle obeying that modelled profile can come to rest within the remaining distance from any speed at or below the ceiling, therefore holds by construction at every step. The shaper does not represent the closed-loop behaviour that determines whether the profile is actually followed. The inner loop's acceleration demands are saturated to the same acceleration and jerk limits that the shaper plans against (Section~\ref{sec:ftlc_baseline}), so the ceiling commands no deceleration that the inner loop is not permitted to demand; whether the loop realises it is a separate question. No closed-loop model of the FTLC, the mixer or the rotor and tilt actuators is used; saturation enters only through the ceilings themselves; disturbances and plant parameter deviations are absent from the plan; and achieved acceleration is not measured, so a tracking shortfall from any of these consumes the reserve of $\kappa_{\mathrm{s}}$ and does not appear in the plan. This bounds the safety claim precisely. The shaper guarantees that no forwarded command exceeds what is kinematically achievable under the modelled profile; whether the inner loop realises that profile within the reported envelope is a closed-loop property, which the safety results of Section~\ref{sec:res_safety} measure and the shaper does not certify.

The guarantee established in this paper, that every forwarded command is stop-feasible, applies unconditionally during training and only conditionally at deployment, and the two should not be conflated.
During training, the shaper's enforcement step \eqref{eq:veff} is active at every step by construction, independent of the current policy's competence.
This is what permits the randomly initialised Stage~1 policy, and the warm-started policies of the later stages, to explore without producing an attitude, rate or overspeed violation at any gate-pass evaluation of the primary condition (Section~\ref{sec:res_safety}).
At deployment, the shaper can equally be left active, in which case the same guarantee holds, or removed, in which case safety becomes a property of what the trained policy has itself learned rather than of an external enforcement mechanism.
The enforcement-isolation campaign of Section~\ref{sec:res_enforcement} tests the second case directly on ten frozen Stage~1 policies, each evaluated on one fixed evaluation set with enforcement active and with it removed.
For the four gate-pass policies of the primary condition, removing enforcement cost between 8 and 78 percentage points of random-target success, in the order of the training each received before its gate, and the size of the loss followed the fraction of steps that were still clipped. The five policies of the clipping-only condition, which succeed with about nine steps in ten clipped, fell to near zero without it.
No gate-pass policy had internalised the limits fully, and the dependence on enforcement decreases with training rather than vanishing at the gate.
The intended deployment configuration keeps the shaper active throughout this paper's evaluation scope; the evaluation with enforcement removed is a diagnostic device that isolates the contribution of enforcement from that of the learning signal; it does not describe how the system would be deployed.
Feasibility of the forwarded command during training is therefore an architectural guarantee that holds by construction; the closed-loop safety it supports is measured at the periodic evaluations and reported in Section~\ref{sec:res_safety}.
Safety at deployment without the shaper is an empirical property of the learned policy that this paper measures on ten frozen Stage~1 policies and does not extrapolate beyond.

\noindent\textbf{Limitations.} Four limitations bound the evaluation. First, the Stage~5 comparison with the classical cascade rests on one seed, because one seed of five reached the Stage~5 gate. It is a single-chain case study and does not establish statistically generalisable equivalence between the RL outer loop and the cascade. The survival table states where the others were lost and by which rule, the Stage~5 rows are reported as single runs without across-seed statistics, and the claims that rest on five seeds are those at Stage~1, where the shaper's roles are isolated. Second, the curriculum lost seeds at every stage by rule, and the rules themselves, the performance guard at episode 4{,}500 and the stage budgets, were fixed before the runs and not revisited. A deeper warm-start dip than those observed, or a slower recovery, would end a run that might have passed later; the Stage~4 traces show recoveries from under 4\% that cleared the guard with margin but not with certainty. Third, no external safe-RL method was implemented on this platform. The signals-only and no-shaper conditions are internal analogues of the penalty-based families discussed above, and the necessity of enforcement is therefore established against internal ablations only. Fourth, every campaign reported here supplies the shaper and the policy with ground-truth state, on a nominal plant, without wind. The demonstrated effectiveness is therefore limited to nominal simulation conditions, and robustness to sensor noise, wind disturbances, actuator delays and model uncertainties requires further validation. Three channels act directly on the shaper's computation, namely sensor noise, actuator delay and state-estimation uncertainty, and the shaper's behaviour under them remains uncharacterised.
Sensor noise on the position error $e_i$ and the inertial velocity $V_i$ enters the plan directly, through $v_{\mathrm{toward}}$ and $d_{\mathrm{eff}}$ in \eqref{eq:vtoward} and~\eqref{eq:deff}, through the branch test $d_{\mathrm{stop}}(v_{\mathrm{toward}}) > d_{\mathrm{eff}}$, and, through the measured tilt and roll, into the vertical ceiling of \eqref{eq:amaxZ}.
Because the ceiling is a square-root function of the remaining distance and the branch test is a threshold, zero-mean noise would not average out; it would appear as step-to-step jitter in the ceiling and as spurious switching between the two branches near the feasibility boundary.
The smoothness score of \eqref{eq:smooth} penalises jitter in the agent's command; jitter in the ceiling it is clipped to is unpenalised, and neither has been exercised under noisy inputs.
Actuator delay is represented in the plan only as the first-order lag of \eqref{eq:alpha} and the jerk limit of \eqref{eq:jerk}, both with the nominal $0.10\,\mathrm{s}$ constant.
A pure transport delay, or a response slower than that constant, reduces the deceleration realised within the planned distance and consumes the fixed reserve of $\kappa_{\mathrm{s}}$, and the shortfall does not appear in the plan, as discussed above.
State-estimation uncertainty, from filtering position, attitude and velocity on hardware rather than reading them from the simulator, would additionally introduce estimation lag into the quality score, which is computed against the current-step state.
A lagged estimate could charge a quality penalty to a command that was appropriate for the vehicle's true state one or more steps earlier.
Every campaign in this paper runs with ground-truth state, without wind and on the nominal plant, so that the shaper's properties are established first on the plant it was trained on.
Characterising these channels, together with wind and plant model uncertainty, by repeating the campaigns on the same fixed evaluation sets under state estimation, wind and plant perturbation, is deferred from this paper and remains a necessary step before the demonstrated effectiveness can be extended beyond the nominal simulated setting.

\section{Conclusion}
\label{sec:conclusion}

This paper presented the Physics-Aware Action Shaper, a dual-role mechanism at the reinforcement learning (RL)--classical control interface.
From one per-axis stop-feasibility computation it both clips the agent's velocity command to a ceiling whose acceleration and jerk limits are derived at run time from the vehicle's tilt and roll authority, and returns the plan velocity, a command quality score and a command smoothness score to the agent as observations and reward terms.
Twin Delayed Deep Deterministic Policy Gradient (TD3) is used without modification, and the limits come from the vehicle's kinematics at the current state rather than from a hand-derived constraint formulation that would need re-deriving for every new platform or operating condition.

Evaluated through a five-stage curriculum on a simulated quad tilt-rotor vertical take-off and landing (VTOL) platform, with five seeds per condition and survival-gated promotion, the primary condition passed every stage on at least one seed, losing seeds only by pre-registered stopping rules. Every result was obtained on the nominal simulated plant, with ground-truth state and without wind.
Enforcement acted on every step by construction, and at the periodic evaluations it confined attitude terminations to under 10\% of evaluation episodes in the surviving runs early in the first stage and to zero at every curriculum gate, with no rate or overspeed termination in any evaluation.
Command quality rose on each axis at the checkpoints at which clipping fell, and command smoothness was already high before it was rewarded, with enforcement rather than the observation signal as its source.
Ablation at the first stage showed that no reduced condition passed the gate; without the shaper no seed learned, the signals without enforcement produced three failure modes and no policy that internalised the limits, and enforcement without the signals produced policies that succeeded only while enforcement acted.

Two further results bound what the trained policies have learned.
Removing enforcement at inference from the gate-pass policies of the primary condition cost between 8 and 78 percentage points of success, in the order of the training each had received; the dependence on enforcement decreases with training but does not vanish at the gate.
The shaper's guarantee, the stop-feasibility of every forwarded command, therefore holds unconditionally during training; safety at deployment without the shaper depends on what the policy has learned. That guarantee is kinematic. The safety and stability of the complete closed loop were observed in the simulated evaluations, and no analytical guarantee is established for them.
At the top of the curriculum the shaped RL outer loop reached the full envelope at parity with a classical Finite Time Lyapunov Control (FTLC) cascade on identical episodes with the same inner loop. This result is a single-chain case study on one seed; no ranking between the two is drawn and statistical equivalence is not established.

Three directions remain.
The first addresses a limitation of this paper, the absence of an external safe-RL baseline, by confirming the necessity argument against an external safe-RL implementation on this platform, which the internal ablations approximate but do not replace.
The second is to validate robustness to sensor noise, wind disturbances, actuator delays, state-estimation uncertainty and model uncertainties, which the evaluation environment already supports and this paper leaves at the nominal setting.
The third is to carry the kinematic guarantee toward hardware, where it must be joined to a certificate of closed-loop safety and stability.

\section*{Acknowledgment}
This work was supported by the Mechanical and Aerospace Engineering
Department, College of Engineering, United Arab Emirates University (UAEU),
through a university grant (Grant Code: G00005299).

The authors used Claude (Anthropic) to assist with structuring, outlining and 
formatting according to the LaTeX template throughout the main body of this article, 
and QuillBot for additional language and grammar refinement. Beyond language 
refinement no additional text outside of the authors' own words was autonomously 
generated by these tools. All content was written, reviewed, and edited by the 
authors, who take full responsibility for the final work.

\bibliographystyle{IEEEtran}
\bibliography{references}

\begin{thebibliography}{10}
\providecommand{\url}[1]{#1}
\csname url@samestyle\endcsname
\providecommand{\newblock}{\relax}
\providecommand{\bibinfo}[2]{#2}
\providecommand{\BIBentrySTDinterwordspacing}{\spaceskip=0pt\relax}
\providecommand{\BIBentryALTinterwordstretchfactor}{4}
\providecommand{\BIBentryALTinterwordspacing}{\spaceskip=\fontdimen2\font plus
\BIBentryALTinterwordstretchfactor\fontdimen3\font minus
  \fontdimen4\font\relax}
\providecommand{\BIBforeignlanguage}[2]{{%
\expandafter\ifx\csname l@#1\endcsname\relax
\typeout{** WARNING: IEEEtran.bst: No hyphenation pattern has been}%
\typeout{** loaded for the language `#1'. Using the pattern for}%
\typeout{** the default language instead.}%
\else
\language=\csname l@#1\endcsname
\fi
#2}}
\providecommand{\BIBdecl}{\relax}
\BIBdecl

\bibitem{Bauersfeld2021}
\BIBentryALTinterwordspacing
L.~Bauersfeld, L.~Spannagl, G.~Ducard, and C.~Onder, ``{MPC} flight control for
  a tilt-rotor {VTOL} aircraft,'' \emph{IEEE Trans. Aerosp. Electron. Syst.},
  vol.~57, no.~4, pp. 2395--2409, Aug. 2021. [Online]. Available:
  \url{https://doi.org/10.1109/TAES.2021.3061819}
\BIBentrySTDinterwordspacing

\bibitem{Cardoso2021}
\BIBentryALTinterwordspacing
D.~N. Cardoso, S.~Esteban, and G.~V. Raffo, ``A new robust adaptive mixing
  control for trajectory tracking with improved forward flight of a tilt-rotor
  {UAV},'' \emph{ISA Trans.}, vol. 110, pp. 86--104, Apr. 2021. [Online].
  Available: \url{https://doi.org/10.1016/j.isatra.2020.10.040}
\BIBentrySTDinterwordspacing

\bibitem{Hwangbo2017}
\BIBentryALTinterwordspacing
J.~Hwangbo, I.~Sa, R.~Siegwart, and M.~Hutter, ``Control of a quadrotor with
  reinforcement learning,'' \emph{IEEE Robot. Autom. Lett.}, vol.~2, no.~4, pp.
  2096--2103, Oct. 2017. [Online]. Available:
  \url{https://doi.org/10.1109/LRA.2017.2720851}
\BIBentrySTDinterwordspacing

\bibitem{Azar2021}
\BIBentryALTinterwordspacing
A.~T. Azar, A.~Koubaa, N.~{Ali Mohamed}, H.~A. Ibrahim, Z.~F. Ibrahim,
  M.~Kazim, A.~Ammar, B.~Benjdira, A.~M. Khamis, I.~A. Hameed, and G.~Casalino,
  ``Drone deep reinforcement learning: {A} review,'' \emph{Electronics},
  vol.~10, no.~9, Apr. 2021, {A}rt. no. 999. [Online]. Available:
  \url{https://doi.org/10.3390/electronics10090999}
\BIBentrySTDinterwordspacing

\bibitem{Koch2018}
\BIBentryALTinterwordspacing
W.~Koch, R.~Mancuso, R.~West, and A.~Bestavros, ``Reinforcement learning for
  {UAV} attitude control,'' \emph{ACM Trans. Cyber-Phys. Syst.}, vol.~3, no.~2,
  pp. 1--21, Apr. 2019. [Online]. Available:
  \url{https://doi.org/10.1145/3301273}
\BIBentrySTDinterwordspacing

\bibitem{Annaswamy2023}
\BIBentryALTinterwordspacing
A.~M. Annaswamy, A.~Guha, Y.~Cui, S.~Tang, P.~A. Fisher, and J.~E. Gaudio,
  ``Integration of adaptive control and reinforcement learning for real-time
  control and learning,'' \emph{IEEE Trans. Autom. Control}, vol.~68, no.~12,
  pp. 7740--7755, Dec. 2023. [Online]. Available:
  \url{https://doi.org/10.1109/TAC.2023.3290037}
\BIBentrySTDinterwordspacing

\bibitem{Han2023}
\BIBentryALTinterwordspacing
H.~Han, J.~Cheng, Z.~Xi, and M.~Lv, ``Symmetric actor--critic deep
  reinforcement learning for cascade quadrotor flight control,''
  \emph{Neurocomputing}, vol. 559, Nov. 2023, {A}rt. no. 126789. [Online].
  Available: \url{https://doi.org/10.1016/j.neucom.2023.126789}
\BIBentrySTDinterwordspacing

\bibitem{Li2022}
\BIBentryALTinterwordspacing
S.~Li, P.~Durdevic, and Z.~Yang, ``Trajectory tracking of underactuated {VTOL}
  aerial vehicles with unknown system parameters via {IRL},'' \emph{IEEE Trans.
  Autom. Control}, vol.~67, no.~6, pp. 3043--3050, Jun. 2022. [Online].
  Available: \url{https://doi.org/10.1109/TAC.2021.3095031}
\BIBentrySTDinterwordspacing

\bibitem{Tian2019}
\BIBentryALTinterwordspacing
B.~Tian, J.~Cui, H.~Lu, Z.~Zuo, and Q.~Zong, ``Adaptive finite-time attitude
  tracking of quadrotors with experiments and comparisons,'' \emph{IEEE Trans.
  Ind. Electron.}, vol.~66, no.~12, pp. 9428--9438, Dec. 2019. [Online].
  Available: \url{https://doi.org/10.1109/TIE.2019.2892698}
\BIBentrySTDinterwordspacing

\bibitem{Fujimoto2018}
\BIBentryALTinterwordspacing
S.~Fujimoto, H.~van Hoof, and D.~Meger, ``Addressing function approximation
  error in actor-critic methods,'' in \emph{Proc. 35th Int. Conf. Mach. Learn.
  (ICML)}, ser. Proc. Mach. Learn. Res., vol.~80, Jul. 2018, pp. 1587--1596.
  [Online]. Available: \url{https://proceedings.mlr.press/v80/fujimoto18a.html}
\BIBentrySTDinterwordspacing

\bibitem{Lillicrap2016}
\BIBentryALTinterwordspacing
T.~P. Lillicrap, J.~J. Hunt, A.~Pritzel, N.~Heess, T.~Erez, Y.~Tassa,
  D.~Silver, and D.~Wierstra, ``Continuous control with deep reinforcement
  learning,'' in \emph{Proc. 4th Int. Conf. Learn. Represent. (ICLR)}, May
  2016. [Online]. Available: \url{https://arxiv.org/abs/1509.02971}
\BIBentrySTDinterwordspacing

\bibitem{Zhang2022}
\BIBentryALTinterwordspacing
S.~Zhang, Y.~Li, and Q.~Dong, ``Autonomous navigation of {UAV} in
  multi-obstacle environments based on a deep reinforcement learning
  approach,'' \emph{Appl. Soft Comput.}, vol. 115, Jan. 2022, {A}rt. no.
  108194. [Online]. Available: \url{https://doi.org/10.1016/j.asoc.2021.108194}
\BIBentrySTDinterwordspacing

\bibitem{Wang2019}
\BIBentryALTinterwordspacing
C.~Wang, J.~Wang, Y.~Shen, and X.~Zhang, ``Autonomous navigation of {UAVs} in
  large-scale complex environments: {A} deep reinforcement learning approach,''
  \emph{IEEE Trans. Veh. Technol.}, vol.~68, no.~3, pp. 2124--2136, Mar. 2019.
  [Online]. Available: \url{https://doi.org/10.1109/TVT.2018.2890773}
\BIBentrySTDinterwordspacing

\bibitem{Achiam2017}
\BIBentryALTinterwordspacing
J.~Achiam, D.~Held, A.~Tamar, and P.~Abbeel, ``Constrained policy
  optimization,'' in \emph{Proc. 34th Int. Conf. Mach. Learn. (ICML)}, ser.
  Proc. Mach. Learn. Res., vol.~70, Aug. 2017, pp. 22--31. [Online]. Available:
  \url{https://proceedings.mlr.press/v70/achiam17a.html}
\BIBentrySTDinterwordspacing

\bibitem{Fisac2017}
\BIBentryALTinterwordspacing
J.~F. Fisac, A.~K. Akametalu, M.~N. Zeilinger, S.~Kaynama, J.~Gillula, and
  C.~J. Tomlin, ``A general safety framework for learning-based control in
  uncertain robotic systems,'' \emph{IEEE Trans. Autom. Control}, vol.~64,
  no.~7, pp. 2737--2752, Jul. 2019. [Online]. Available:
  \url{https://doi.org/10.1109/TAC.2018.2876389}
\BIBentrySTDinterwordspacing

\bibitem{Kochdumper2023}
\BIBentryALTinterwordspacing
N.~Kochdumper, H.~Krasowski, X.~Wang, S.~Bak, and M.~Althoff, ``Provably safe
  reinforcement learning via action projection using reachability analysis and
  polynomial zonotopes,'' \emph{IEEE Open J. Control Syst.}, vol.~2, pp.
  79--92, 2023. [Online]. Available:
  \url{https://doi.org/10.1109/OJCSYS.2023.3256305}
\BIBentrySTDinterwordspacing

\bibitem{Fu2023}
\BIBentryALTinterwordspacing
Y.~Fu, W.~Zhao, and L.~Liu, ``Safe reinforcement learning for transition
  control of ducted-fan {UAVs},'' \emph{Drones}, vol.~7, no.~5, May 2023,
  {A}rt. no. 332. [Online]. Available:
  \url{https://doi.org/10.3390/drones7050332}
\BIBentrySTDinterwordspacing

\bibitem{Dalal2018}
\BIBentryALTinterwordspacing
G.~Dalal, K.~Dvijotham, M.~Vecerik, T.~Hester, C.~Paduraru, and Y.~Tassa,
  ``Safe exploration in continuous action spaces,'' arXiv:1801.08757, Jan.
  2018. [Online]. Available: \url{https://arxiv.org/abs/1801.08757}
\BIBentrySTDinterwordspacing

\bibitem{Gros2020}
\BIBentryALTinterwordspacing
S.~Gros, M.~Zanon, and A.~Bemporad, ``Safe reinforcement learning via
  projection on a safe set: {H}ow to achieve optimality?''
  \emph{IFAC-PapersOnLine}, vol.~53, no.~2, pp. 8076--8081, 2020. [Online].
  Available: \url{https://doi.org/10.1016/j.ifacol.2020.12.2276}
\BIBentrySTDinterwordspacing

\bibitem{Suttle2024}
\BIBentryALTinterwordspacing
W.~A. Suttle, V.~K. Sharma, K.~C. Kosaraju, S.~Sivaranjani, J.~Liu, V.~Gupta,
  and B.~M. Sadler, ``Sampling-based safe reinforcement learning for nonlinear
  dynamical systems,'' in \emph{Proc. 27th Int. Conf. Artif. Intell. Statist.
  (AISTATS)}, ser. Proc. Mach. Learn. Res., vol. 238, May 2024, pp. 4420--4428.
  [Online]. Available: \url{https://proceedings.mlr.press/v238/suttle24a.html}
\BIBentrySTDinterwordspacing

\bibitem{Markgraf2025}
\BIBentryALTinterwordspacing
H.~Markgraf, S.~Sawant, H.~Krasowski, L.~Sch{\"{a}}fer, S.~Gros, and
  M.~Althoff, ``Safe reinforcement learning using action projection:
  {S}afeguard the policy or the environment?'' arXiv:2509.12833, Sep. 2025.
  [Online]. Available: \url{https://arxiv.org/abs/2509.12833}
\BIBentrySTDinterwordspacing

\bibitem{Bejarano2025}
\BIBentryALTinterwordspacing
F.~{Pizarro Bejarano}, L.~Brunke, and A.~P. Schoellig, ``Safety filtering while
  training: {I}mproving the performance and sample efficiency of reinforcement
  learning agents,'' \emph{IEEE Robot. Autom. Lett.}, vol.~10, no.~1, pp.
  788--795, Jan. 2025. [Online]. Available:
  \url{https://doi.org/10.1109/LRA.2024.3512374}
\BIBentrySTDinterwordspacing

\bibitem{Sootla2022}
\BIBentryALTinterwordspacing
A.~Sootla, A.~I. Cowen-Rivers, T.~Jafferjee, Z.~Wang, D.~H. Mguni, J.~Wang, and
  H.~Bou-Ammar, ``Saut{\'{e}} {RL}: {A}lmost surely safe reinforcement learning
  using state augmentation,'' in \emph{Proc. 39th Int. Conf. Mach. Learn.
  (ICML)}, ser. Proc. Mach. Learn. Res., vol. 162, Jul. 2022, pp.
  20\,423--20\,443. [Online]. Available:
  \url{https://proceedings.mlr.press/v162/sootla22a.html}
\BIBentrySTDinterwordspacing

\bibitem{Erkorkmaz2001}
\BIBentryALTinterwordspacing
K.~Erkorkmaz and Y.~Altintas, ``High speed {CNC} system design. {P}art {I}:
  {J}erk limited trajectory generation and quintic spline interpolation,''
  \emph{Int. J. Mach. Tools Manuf.}, vol.~41, no.~9, pp. 1323--1345, Jul. 2001.
  [Online]. Available: \url{https://doi.org/10.1016/S0890-6955(01)00002-5}
\BIBentrySTDinterwordspacing

\bibitem{Fang2019}
\BIBentryALTinterwordspacing
Y.~Fang, J.~Hu, W.~Liu, Q.~Shao, J.~Qi, and Y.~Peng, ``Smooth and time-optimal
  {S}-curve trajectory planning for automated robots and machines,''
  \emph{Mech. Mach. Theory}, vol. 137, pp. 127--153, Jul. 2019. [Online].
  Available: \url{https://doi.org/10.1016/j.mechmachtheory.2019.03.019}
\BIBentrySTDinterwordspacing

\bibitem{Bachler2026}
\BIBentryALTinterwordspacing
J.~Bachler, A.~Steinert, S.~Hafner, and F.~Holzapfel, ``Jerk-based control
  allocation for aerial vehicles with tilting rotors,'' \emph{ASME Lett. Dyn.
  Syst. Control}, vol.~6, no.~2, Apr. 2026, Art. no. 021001. [Online]. Available:
  \url{https://doi.org/10.1115/1.4070054}
\BIBentrySTDinterwordspacing

\bibitem{Jenelten2024}
\BIBentryALTinterwordspacing
F.~Jenelten, J.~He, F.~Farshidian, and M.~Hutter, ``{DTC}: {D}eep tracking
  control,'' \emph{Sci. Robot.}, vol.~9, no.~86, Jan. 2024, {A}rt. no.
  eadh5401. [Online]. Available:
  \url{https://doi.org/10.1126/scirobotics.adh5401}
\BIBentrySTDinterwordspacing

\bibitem{Peng2018}
\BIBentryALTinterwordspacing
X.~B. Peng, P.~Abbeel, S.~Levine, and M.~van~de Panne, ``{DeepMimic}:
  {E}xample-guided deep reinforcement learning of physics-based character
  skills,'' \emph{ACM Trans. Graph.}, vol.~37, no.~4, pp. 1--14, Aug. 2018.
  [Online]. Available: \url{https://doi.org/10.1145/3197517.3201311}
\BIBentrySTDinterwordspacing

\bibitem{Kang2023}
\BIBentryALTinterwordspacing
D.~Kang, J.~Cheng, M.~Zamora, F.~Zargarbashi, and S.~Coros, ``{RL} +
  model-based control: {U}sing on-demand optimal control to learn versatile
  legged locomotion,'' \emph{IEEE Robot. Autom. Lett.}, vol.~8, no.~10, pp.
  6619--6626, Oct. 2023. [Online]. Available:
  \url{https://doi.org/10.1109/LRA.2023.3307008}
\BIBentrySTDinterwordspacing

\bibitem{Huang2023}
\BIBentryALTinterwordspacing
C.~Huang, G.~Wang, Z.~Zhou, R.~Zhang, and L.~Lin, ``Reward-adaptive
  reinforcement learning: {D}ynamic policy gradient optimization for bipedal
  locomotion,'' \emph{IEEE Trans. Pattern Anal. Mach. Intell.}, vol.~45, no.~6,
  pp. 7686--7695, Jun. 2023. [Online]. Available:
  \url{https://doi.org/10.1109/TPAMI.2022.3223407}
\BIBentrySTDinterwordspacing

\bibitem{VanMoffaert2013}
\BIBentryALTinterwordspacing
K.~{Van Moffaert}, M.~M. Drugan, and A.~Now{\'e}, ``Scalarized multi-objective
  reinforcement learning: {N}ovel design techniques,'' in \emph{Proc. IEEE
  Symp. Adapt. Dyn. Program. Reinforcement Learn. (ADPRL)}, 2013, pp. 191--199.
  [Online]. Available: \url{https://doi.org/10.1109/ADPRL.2013.6615007}
\BIBentrySTDinterwordspacing

\bibitem{Abouelazm2024}
\BIBentryALTinterwordspacing
A.~Abouelazm, J.~Michel, and J.~M. Z{\"{o}}llner, ``A review of reward
  functions for reinforcement learning in the context of autonomous driving,''
  in \emph{Proc. IEEE Intell. Vehicles Symp. (IV)}, Jeju Island, South Korea,
  Jun. 2024, pp. 156--163. [Online]. Available:
  \url{https://doi.org/10.1109/IV55156.2024.10588385}
\BIBentrySTDinterwordspacing

\bibitem{MathWorks2026}
\BIBentryALTinterwordspacing
{The MathWorks, Inc.}, ``Design and tune controller for {VTOL} {UAV},'' UAV
  Toolbox documentation, {A}ccessed: Mar. 15, 2026. [Online]. Available:
  \url{https://www.mathworks.com/help/uav/ug/design-tune-controller-vtol-uav.html}
\BIBentrySTDinterwordspacing

\bibitem{PavanN2020}
\BIBentryALTinterwordspacing
{Pavan N}, ``Design of tiltrotor {VTOL} and development of {Simulink}
  environment for flight simulations,'' M.S. thesis, Indian Inst. Space Sci.
  Technol., 2020. [Online]. Available:
  \url{https://www.researchgate.net/publication/351154528_Design_of_Tiltrotor_VTOL_and_Development_of_Simulink_Environment_for_Flight_Simulations}
\BIBentrySTDinterwordspacing

\bibitem{Mahmood2025}
\BIBentryALTinterwordspacing
A.~Mahmood, W.~F.~A. {Wan Aasim}, M.~Okasha, and M.~S.~A. ElSayed, ``Optimized
  finite time {L}yapunov control for the stabilization of a blended wing body
  {UAV},'' in \emph{Proc. Adv. Sci. Eng. Technol. Int. Conf. (ASET)}, Dubai,
  United Arab Emirates, Sep. 2025, pp. 1--7. [Online]. Available:
  \url{https://doi.org/10.1109/ASET66891.2025.11428017}
\BIBentrySTDinterwordspacing

\bibitem{Bhat2000}
\BIBentryALTinterwordspacing
S.~P. Bhat and D.~S. Bernstein, ``Finite-time stability of continuous
  autonomous systems,'' \emph{SIAM J. Control Optim.}, vol.~38, no.~3, pp.
  751--766, Jan. 2000. [Online]. Available:
  \url{https://doi.org/10.1137/S0363012997321358}
\BIBentrySTDinterwordspacing

\bibitem{Henderson2018}
\BIBentryALTinterwordspacing
P.~Henderson, R.~Islam, P.~Bachman, J.~Pineau, D.~Precup, and D.~Meger, ``Deep
  reinforcement learning that matters,'' in \emph{Proc. AAAI Conf. Artif.
  Intell.}, vol.~32, no.~1, Apr. 2018, pp. 3207--3214. [Online]. Available:
  \url{https://doi.org/10.1609/aaai.v32i1.11694}
\BIBentrySTDinterwordspacing

\bibitem{Agarwal2021}
R.~Agarwal, M.~Schwarzer, P.~S. Castro, A.~Courville, and M.~G. Bellemare,
  ``Deep reinforcement learning at the edge of the statistical precipice,'' in
  \emph{Proc. Adv. Neural Inf. Process. Syst. (NeurIPS)}, vol.~34, 2021, pp.
  29\,304--29\,320.

\end{thebibliography}

\begin{IEEEbiography}[{\includegraphics[width=1in,height=1.25in,clip,keepaspectratio]{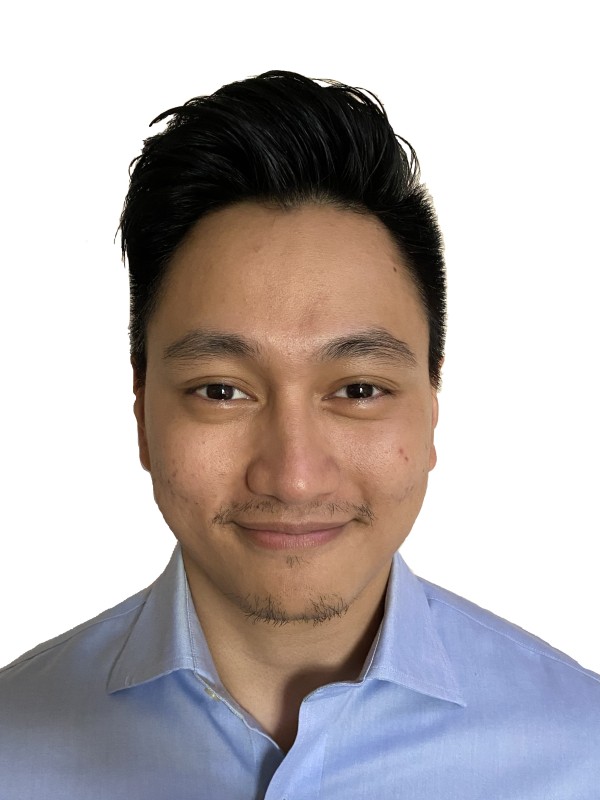}}]{Wan Faris Aizat Wan Aasim}
is currently pursuing the Ph.D. degree with
the Department of Mechanical and Aerospace Engineering, United Arab
Emirates University (UAEU), Al Ain, UAE. While pursuing his Ph.D., he
has worked part-time at the National Space Science and Technology Centre,
UAEU, assisting engineers in structural and thermal analysis simulations
on CubeSats. He received the M.Sc. degree in Advanced Aeronautical
Engineering from Imperial College London, London, U.K., in 2015. From
2016 to 2021, he held a teaching position at ADMAL Aviation College,
Malaysia. His research interests include the development of vertical
take-off and landing (VTOL) platforms, with a particular focus on
efficient control of the transition phase between hover and forward flight.
\end{IEEEbiography}

\begin{IEEEbiography}[{\includegraphics[width=1in,height=1.25in,clip,keepaspectratio]{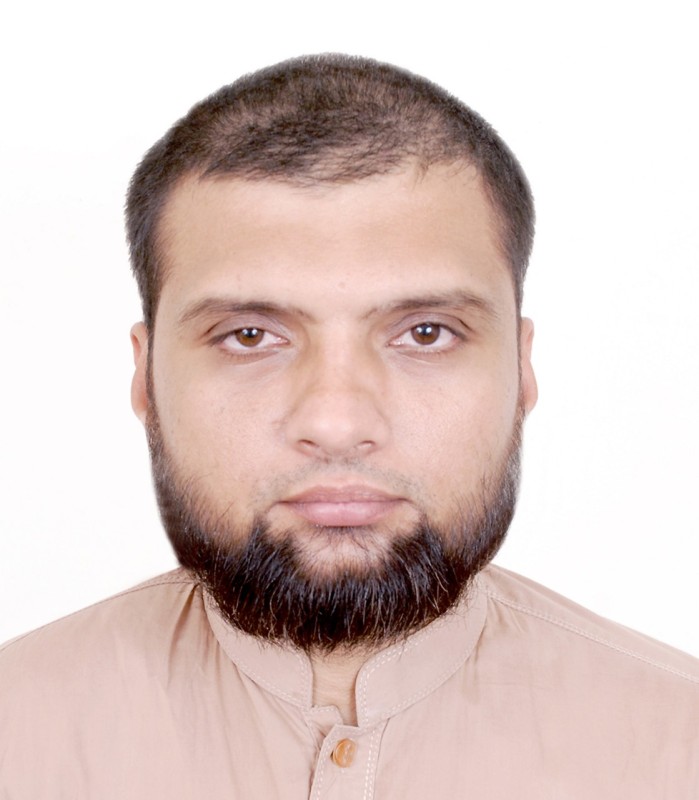}}]{Ahmad Mahmood}
received the B.Sc. degree in Computer Systems Engineering
from the Islamia University of Bahawalpur, Bahawalpur, Pakistan, in
2014, the M.S. degree in Electrical Engineering (Control Systems) from COMSATS Institute of Information and Technology, Islamabad, Pakistan, in 2017, and the Ph.D. degree in Electrical Engineering (Control Systems)
from the Capital University of Science and Technology, Islamabad,
Pakistan, in 2024. He is currently an Assistant Professor with the
Department of Electrical Engineering, University of Management and
Technology, Lahore, Pakistan. His research interests include sliding
mode control, adaptive and nonlinear control, intelligent control,
observer design, AAVs, and gliding vehicles.
\end{IEEEbiography}

\begin{IEEEbiography}[{\includegraphics[width=1in,height=1.25in,clip,keepaspectratio]{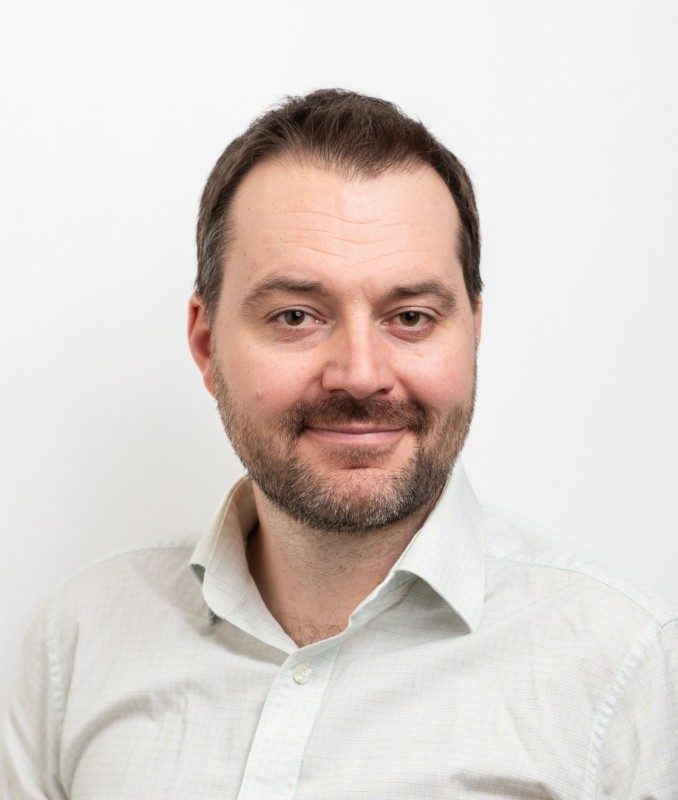}}]{James Richard Forbes}
(Member, IEEE) received the B.A.Sc.\ degree in mechanical engineering
(Honors, Co-op) from the University of Waterloo, Waterloo, ON, Canada, in
2006, and the M.A.Sc.\ and Ph.D.\ degrees in aerospace science and
engineering from the University of Toronto Institute for Aerospace Studies,
Toronto, ON, in 2008 and 2011, respectively.

Dr.\ Forbes is currently a Professor and William Dawson Scholar with the
Department of Mechanical Engineering, McGill University, Montreal, QC,
Canada. He oversees the Dynamics, Estimation, and Control in Aerospace and
Robotics (DECAR) lab. DECAR conducts both theoretical and experimental
research in navigation, guidance, and control of robotic systems.

Dr.\ Forbes is a Member of the Centre for Intelligent Machines, a Member of
the Group for Research in Decision Analysis, a Member of the Centre de
Recherches Math\'{e}matiques, a Member of the Trottier Institute for
Sustainability in Engineering and Design, and an Associate Academic Member of
Mila. He was the recipient of the McGill Association of Mechanical Engineers
Professor of the Year Award in 2016, the Engineering Class of 1944
Outstanding Teaching Award in 2018, the Carrie M.\ Derick Award for Graduate
Supervision and Teaching in 2020, the Samuel and Ida Fromson Outstanding
Teaching Award in Engineering in 2024, and the inaugural winner of the Donald
L.\ Mordell EUS Teaching Excellence Award in 2026. Dr.\ Forbes and
co-authors won the International Conference on Robotics and Automation (ICRA)
Best Conference Paper award in 2025. He is currently a Senior Editor for the
International Journal of Robotics Research (IJRR).
\end{IEEEbiography}

\begin{IEEEbiography}[{\includegraphics[width=1in,height=1.25in,clip,keepaspectratio]{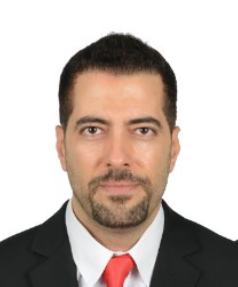}}]{Mohamed Okasha}
(Member, IEEE) is currently an Associate Professor of
Aerospace Engineering with the United Arab Emirates University (UAEU),
Al Ain, UAE, specialising in satellite dynamics, CubeSats, autonomous
aerial vehicles (AAVs), and guidance, navigation, and control systems.
He began his career at the National Authority for Remote Sensing and
Space Sciences (NARSS), Egypt, working on EgyptSat-1 following training
in Ukraine. He received the Ph.D. degree from Old Dominion University,
Norfolk, VA, USA, and conducted postdoctoral research at Yonsei
University, Seoul, South Korea. Prior to joining UAEU, he served at the
International Islamic University Malaysia (IIUM). His research interests focus
on advancements in flight and exploration, particularly in guidance,
navigation, and control.
\end{IEEEbiography}

\EOD
\end{document}